\documentclass{aa}  

\usepackage{graphicx}
\usepackage{xcolor}
\usepackage{float}
\usepackage{chngcntr}
\usepackage{textcomp}
\usepackage{siunitx}
\usepackage{makecell}
\usepackage{rotating}
\usepackage{booktabs}
\usepackage[colorlinks]{hyperref}  
\hypersetup{citecolor=blue} 
\usepackage{pdflscape}

\usepackage{txfonts}
\newcommand{\posydon}{\texttt{POSYDON}}
\newcommand{\kms}{\ensuremath{\mathrm{km\,s^{-1}}}\xspace}

\begin{document}

   \title{Long-period Galactic Wolf-Rayet binaries are truly missing}

   \subtitle{\textbf{Constraints from \textit{Gaia} DR4 astrometry and binary population synthesis}}

    \author{Kunal\ Deshmukh\inst{\ref{inst:kul},\ref{inst:lgi},}\thanks{Corresponding author; \texttt{astro.kunal.deshmukh@gmail.com}} 
          \and
          Hugues\ Sana\inst{\ref{inst:kul},\ref{inst:lgi}}
          \and
          Tomer\ Shenar\inst{\ref{inst:TelAv}}
          \and
          Max\ M.\ Briel\inst{\ref{inst:gen1},\ref{inst:gen2}}
          \and
          Daniel\ Pauli\inst{\ref{inst:kul}}
          \and
          Soetkin\ Janssens\inst{\ref{inst:kul}}
          \and \\
          Karan\ Dsilva\inst{\ref{inst:ulb},\ref{inst:blu}}
          \and
          Pablo\ Huijse\inst{\ref{inst:kul}}
          \and 
          Laurent\ Mahy\inst{\ref{inst:rob}}
          \and 
          Jasmine\ Vrancken\inst{\ref{inst:kul}}
          }

   \institute{{Leuven Centre for Astrophysics, Institute of Astronomy, KU Leuven, Celestijnenlaan 200D bus 2401, 3001 Leuven, Belgium \label{inst:kul}}
        \and 
             {Leuven Gravity Institute, KU Leuven, Celestijnenlaan 200D, box 2415
             3001 Leuven, Belgium \label{inst:lgi}}
        \and
            {The School of Physics and Astronomy, Tel Aviv University, Tel Aviv 6997801, Israel\label{inst:TelAv}}
        \and
            {D\'epartement d'Astronomie, Universit\'e de Gen\`eve, Chemin Pegasi 51, CH-1290 Versoix, Switzerland \label{inst:gen1}}
        \and
            {Gravitational Wave Science Center (GWSC), Universit\'e de Gen\`eve, CH-1211 Geneva, Switzerland \label{inst:gen2}}
        \and
            {Institut d'Astronomie et d'Astrophysique, Universit\'e Libre de Bruxelles CP 226, Avenue Franklin Roosevelt 50, 1050 Brussels, Belgium \label{inst:ulb}}
        \and
            {Brussels Laboratory of the Universe (BLU-ULB), Universit\'e libre de Bruxelles, Brussels, Belgium \label{inst:blu}}
        \and
            {Royal Observatory of Belgium, Ringlaan 3, 1180 Brussels, Belgium \label{inst:rob}}
        }
   \date{Received; Accepted}

  \abstract
  {Wolf-Rayet (WR) stars are among the final evolutionary stages of the most massive stars. How often they reside in binaries, and at what orbital periods, is shaped by how stable mass transfer is and how it ends. Stable Case~B mass transfer is expected to produce many WR binaries with periods of hundreds to thousands of days, but small spectroscopic and interferometric surveys suggest that such systems are rare.}
   {We aim to use epoch astrometric observations released as part of {\it Gaia} Data Release 4 (DR4) to test binary population synthesis predictions for Galactic WR binaries at long orbital periods.}
   {For 276 Galactic WR stars with reliable {\it Gaia} DR4 epoch astrometry, we fitted a cascade of single-star, acceleration + jerk, and Keplerian orbit models. We calibrated their significance with residual bootstrapping and a leave-one-visit-out test. We then placed mock WR populations from \posydon\ at the observed locations and analyzed their simulated epoch astrometry with the same pipeline.}
   {We find 16 WR stars with significant orbital solutions, 12 of which we consider reliable, and 14 with acceleration solutions. We report WR~42c, 105, and 142a as new WR binaries, and our pipeline also reproduces all four WR solutions in the DR4 non-single-star catalog. The \posydon\ models predict 34--59 orbital detections, a factor of 2--5 more than observed for every model variation. The deficit is concentrated at $P \approx 100$--$2000$\,d, where the models predict mostly post-Case~B systems. The acceleration solutions, which trace wider systems that formed largely without interaction, agree with the predicted 13--25 to within a factor of $\approx$2.}
   {Long-period Galactic WR binaries in the post-Case-B period regime are genuinely rare, confirming the WR binary desert suggested by interferometry. Current models over-predict the post-interaction WR binary population, possibly explained by mergers, binary disruption, or donors that are not stripped enough to become WR stars. A smaller post-Case~B population would also mean fewer OB + black hole binaries, and, in turn, fewer merging black hole binaries from this channel.}


   \titlerunning{Long-period Galactic Wolf-Rayet binaries are truly missing}
   
   \maketitle
%

\section{Introduction}

Wolf-Rayet (WR) stars are rare massive stars whose spectra are dominated by strong, broad emission lines of helium, nitrogen, carbon, and oxygen originating in powerful stellar winds \citep{2007Crowther, 2020Sander}. About 10\% of known WR stars are thought to be core H-burning stars with initial masses typically exceeding $M_{\rm ini} \approx 100\,M_\odot$ \citep{1997deKoter}, while the remaining 90\% are classical WR (cWR) stars: evolved, hydrogen-depleted stars that launch powerful winds \citep{2019Shenar, Shenar2026}. In the Galaxy, envelope-stripped stars are thought to exhibit WR spectra for initial masses $M_{\rm ini} \gtrsim 20\,M_\odot$ \citep{2020Shenar, 2022Aguilera}, corresponding roughly to main-sequence progenitors of spectral type O8\,V or earlier \citep{Martins2005}. Envelope stripping initially exposes the products of H-burning via the CNO cycle (He and N), giving rise to a WN star. Further mass loss may expose the products of He-burning (C and O), giving rise to a WC or WO star \citep{1976Conti, 2007Crowther, 2022Aguilera}. Classical WR stars thus represent one of the final evolutionary stages of the most massive stars prior to core collapse, leading predominantly to the formation of black holes \citep[BHs;][]{Sukhbold2016, 2019Woosley, Ertl2020}.

It is now well established that the majority of massive stars undergo binary interactions prior to core collapse \citep{2009Mason, 2012Sana, 2013Sana, 2025Sana, 2017Moe}. Such binary interactions are responsible for a wealth of observed phenomena, ranging from X-ray binaries and type Ibc supernovae to gravitational-wave mergers \citep[see review by][]{2023Marchant}. At the same time, key aspects of binary evolution remain poorly constrained, such as the efficiency of stable mass transfer \citep{deMink2007, Lechien2025, Picco2026, Sen2026} and the onset and outcomes of unstable mass transfer \citep{2013IvanovaCE, Ivanova2026, Lau2025}. At the upper-mass end, WR binaries provide particularly stringent tests of binary evolution \citep{Petrovic2005, Shao2016, 2016Shenar, 2019Shenar, 2018Schootemeijer, 2024Schootemeijer, 2024Deshmukh, Nuijten2025}. 

The binary fraction and orbital-period distribution of WR stars are especially constraining in this context. Classical WR stars may form through self-stripping via stellar winds and eruptive mass loss, or through mass transfer in binary systems \citep{1967Paczynski,1976Conti}. The single-star channel may produce either single WR stars or WR binaries with sufficiently long periods that have avoided mass transfer (typically $\log_{10} P\,{[\rm d]} \gtrsim 3$). In contrast,
stable mass transfer initiated during core H-burning (Case A) is expected to predominantly produce short-period WR binaries ($\log_{10} P\,{\rm [d]} \lesssim 1$), while mass transfer initiated after core H exhaustion (Case B) is expected to produce a population of wider ($\log_{10} P\,{\rm [d]} \approx 2-3\,$) WR binaries \citep{2020Langer, 2022Pauli, 2025Xu, 2026Briel}. Conversely, unstable mass transfer may result in a stellar merger with a WR appearance \citep{Ivanova2026}, or, upon successful common-envelope ejection, in
a tight WR binary \citep{2013IvanovaCE, 2026Briel}. The relative incidence of WR binaries at different orbital periods thus provides direct constraints on the stability and outcomes of mass transfer in massive binaries.

The multiplicity of Galactic WR stars has been the subject of numerous investigations over the past decades \citep[e.g.,][]{1998Vanbeveren, 1990Moffat,1998Niemela, 2001vanderHucht}. In a series of three papers, \citet{kd1, kd2, kd3} performed a homogeneous spectroscopic survey of 39 Galactic WR stars (12 WC and 27 WN). For the WN population, they derived an observed binary fraction of $41\pm9\%$ and an intrinsic binary fraction of $52^{+14}_{-12}\%$, with an orbital-period distribution dominated by short-period systems ($P \lesssim 10\,$d). For the WC population, they reported an observed binary fraction of $58\pm14\%$ and inferred a remarkably high intrinsic binary fraction of $96^{+4}_{-22}\%$, with a preference for much longer orbital periods ($P \gtrsim 1\,$yr), albeit relying on a sample of only 12 stars, resulting in substantial statistical uncertainties.

Shortly thereafter, \citet{2024Deshmukh} performed an interferometric survey of 39 Galactic WR stars with VLTI/GRAVITY, extending the parameter space probed by spectroscopic surveys to much longer orbital periods. In contrast to the findings of \citet{kd3}, they found no significant differences between the multiplicity properties of WN and WC stars in their sample. Furthermore, they reported a "WR binary desert" at intermediate and long orbital periods \mbox{($2 \lesssim \log_{10}P\,{\rm [d]} \lesssim 4$)}: the regime expected to be populated by the products of stable Case B mass transfer. However, the statistical significance of the reported
WR binary desert, as well as the apparent differences in the multiplicity properties of WN and WC stars, remains uncertain given the limited sample sizes investigated thus far.

The fourth data release of the \textit{Gaia} mission \citep[\textit{Gaia} DR4;][]{Gaia2026, Arenou2026} offers an unprecedented opportunity to revisit the multiplicity properties of the Galactic WR population through high-precision astrometry. In addition to providing access to a much larger sample, astrometry complements spectroscopic and photometric techniques, which are prone to uncertainties related to the intrinsic variability of WR stars. Here, we exploit the per-source epoch astrometry made available with \textit{Gaia} DR4 \citep{Hernandez2026}  to investigate
the multiplicity properties of 276 Galactic WR stars. Rather than relying on the published non-single-star (NSS) catalog \citep{Arenou2026}, we perform an independent search for
astrometric signatures of binarity, fitting acceleration terms and Keplerian photocenter orbits to the epoch astrometry. To enable a meaningful comparison with theory, we forward-model mock populations of Galactic WR stars using binary evolution models computed with the \posydon\ framework \citep{2023Fragos, 2025Andrews, 2026Briel} through the \textit{Gaia} DR4 analysis pipeline developed in this work. 

The paper is structured as follows: Section~\ref{sec:sample} describes the \textit{Gaia} DR4 data and sample selection. Section~\ref{sec:epoch} presents our analysis of the epoch astrometry: the astrometric model cascade, how we assess significance and robustness, how we validate the orbital solutions, and how our results compare with the DR4 catalog. Section~\ref{sec:mock} describes how we build the mock WR populations from \posydon\ and run them through the same pipeline. Section~\ref{sec:discussion} discusses our detections and their limitations, and compares the observed and mock populations. We summarize our conclusions in Sect.~\ref{sec:conclusions}. The appendices list the known and new WR binaries in our sample, comment on individual systems, and tabulate the full results of the astrometric cascade.


\section{Observations and sample selection}
\label{sec:sample}

We leverage the per-source epoch astrometry provided as part of {\it Gaia} DR4 and described in \citet{Hernandez2026}. First, we cross-match all Galactic WRs that have DR3 IDs from the Galactic WR Catalog \citep{2015RossloweCrowther} with the DR4 epoch astrometry catalog. We require every source to have its own astrometric solution (as opposed to an environment solution), and reject any source with \texttt{unreliable\_astrometry = True} or \texttt{blended = 1}. This results in an initial sample of 450 WRs. We cross-match this with the {\it Gaia} NSS catalog and find only four stars (WR 56-2, 70, 93, and 143) with astrometric orbital or acceleration solutions derived following the selection and analysis described in \citet{Arenou2026}. 

In order to define a sample suitable for reliable binary searches and subsequent comparison with mock populations based on models, we apply a parallax significance cut. This step ensures that we can place the mock populations around the Galaxy and account for their extinction with a clean selection of WRs. For all 450 sources, we first correct the DR4 parallax for the zero-point bias using the equation:
\begin{equation}
\varpi_{\rm c} = \varpi - \texttt{tentative\_parallax\_bias}.
\end{equation}
We then select stars that have $\varpi_{\rm c}/\sqrt{\sigma_{\varpi}^2+0.007^2}\geq5$, where $\sigma_{\varpi}$ is the parallax error, and 0.007 mas is added in quadrature to account for the uncertainty in the parallax bias \citep{Lindegren_et_al_2026,Fabricius_et_al_2026}. 

Such a selection could potentially exclude unmodeled binaries that get a spurious parallax in DR4. To check and include such stars, we ran our binary search routine (described in Sect.\,\ref{sec:epoch}) on all remaining targets to look for such cases, and found only one (WR~105). In total, our final sample thus includes 276 Galactic WRs (including the four astrometric binaries/candidates from NSS), listed collectively in Tables\,\ref{tab:12par}, \ref{tab:12par_flagged}, \ref{tab:9par}, and \ref{tab:5par}.

Our parallax cut also acts as a magnitude limit: the selection is $\gtrsim$90\% complete for $G<14$, falls to 50\% at $G\approx16$, and excludes all stars fainter than $G=18$. The sample therefore favors nearby and/or less extincted WRs. The sample is not biased against any WR sub-type, with the WN:WC ratio at 1.5 among both the selected and the rejected stars (WN/WC transition stars are split between the two subtypes, WO stars are added to the WC sample). At fixed $G$, previously known binaries are not over-represented among the selected stars, so the cut does not itself favor binaries.

\begin{figure}
    \centering
    \includegraphics[trim={0cm 0cm 0cm 0cm}, clip,width=0.99\linewidth]{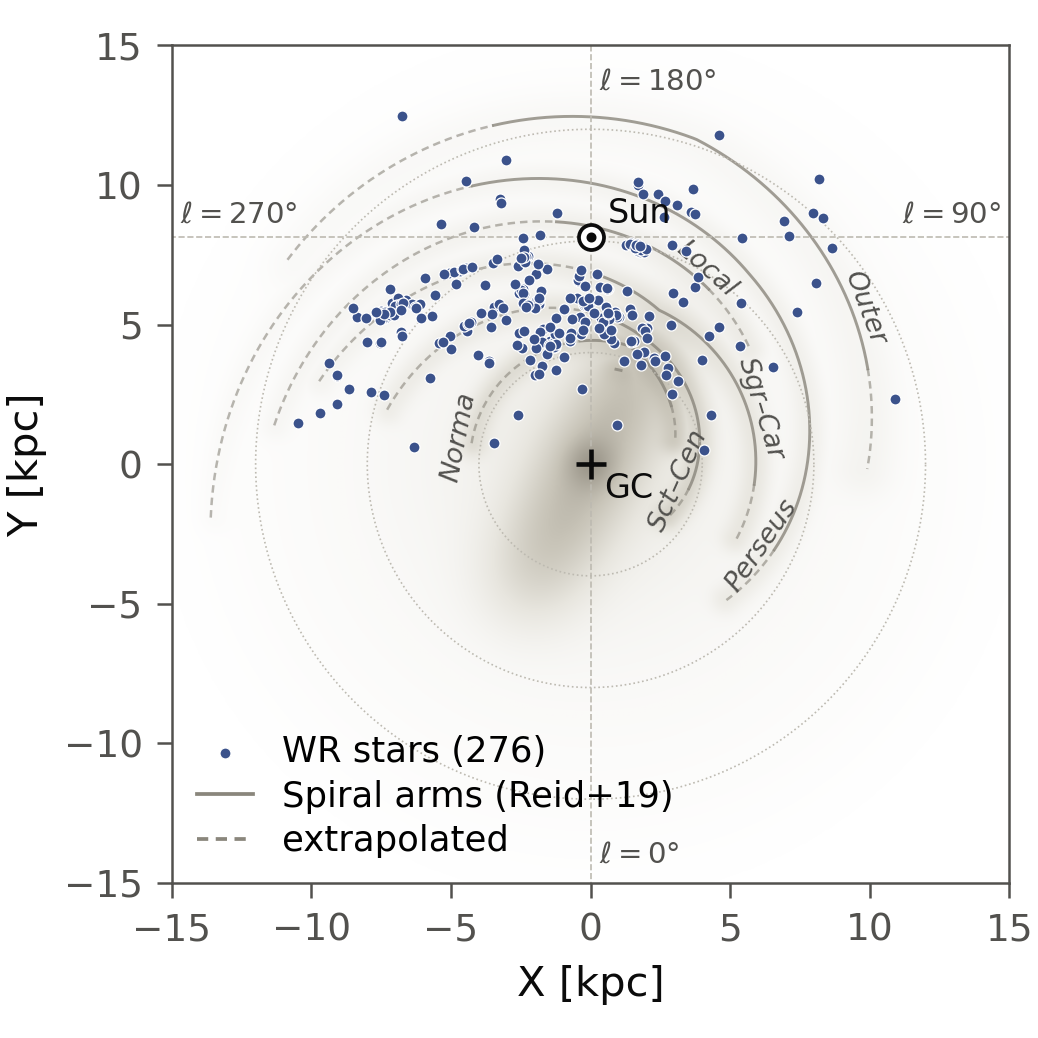}
    \caption{The Galactic distribution of our selected sample of 276 WRs. Galactic center (GC) and spiral arms based on \citet{2019Reid} are shown for reference.}
    \label{fig:sky-dist}
\end{figure}

\begin{figure}
    \centering
    \includegraphics[trim={0cm 0cm 0cm 0cm}, clip,width=0.99\linewidth]{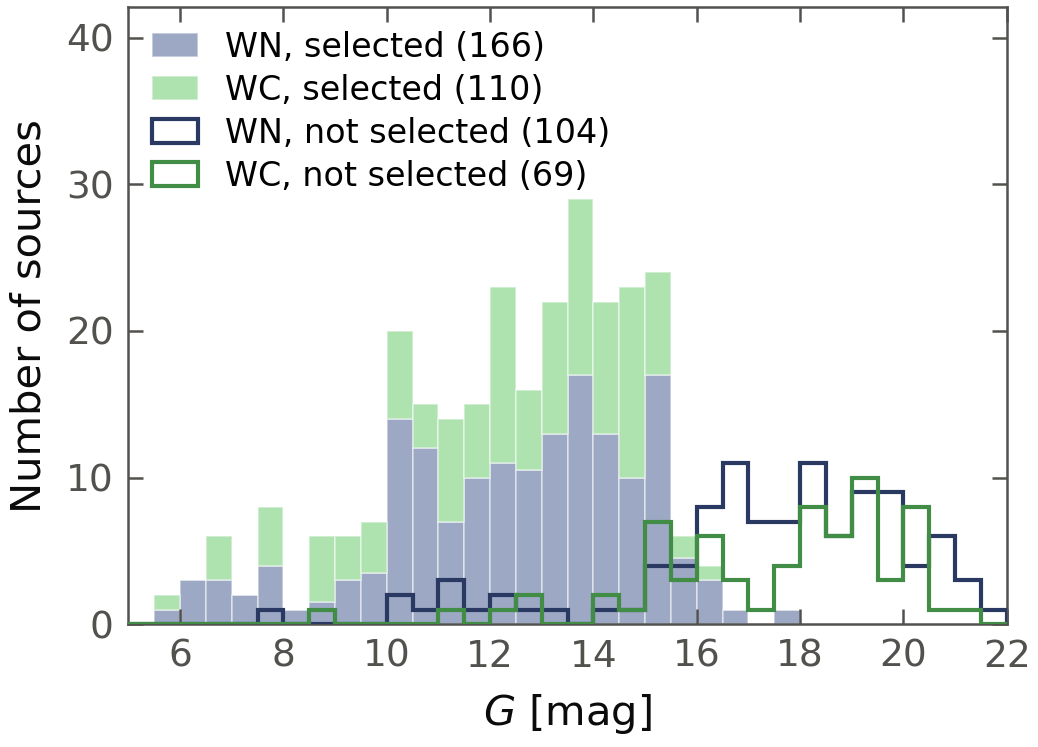}
    \caption{The $G$-band magnitude distribution of the selected (filled) and unselected (hollow) WRs as described in Section\,\ref{sec:sample}. WN stars are shown in blue and WC in green.}
    \label{fig:G-hist}
\end{figure}

\section{Epoch astrometry analysis}
\label{sec:epoch}

Taking advantage of a modest sample size of 276 targets, we adopt an agnostic approach to search for astrometric binary signals. We do not apply the default selection criteria used for astrometric binary processing in DR4 \citep[App. B in][]{Arenou2026}, and instead add per-target flags based on their criteria whenever needed.

From the epoch astrometry, we retrieve along-scan (AL) measurements from the astrometric field (AF) CCDs (indices 1--9) that are flagged \texttt{used\_by\_agis\_al}, and have finite values for the photocenter position $w$, error, and time of observation. Using individual CCD measurements and adding \texttt{agis\_source\_excess\_noise} in quadrature to the corresponding errors, per-transit data are binned with inverse-variance weighting. A pseudocolor term is also included in a similar manner to \citet{Arenou2026}.

\subsection{Astrometric model cascade}

For each source, we fit a sequence of nested astrometric models to the binned AL measurements, following the cascade approach described in \citet{2024ElBadry}. We attempt the following three models in order: (i) the 5-parameter single-star solution, which includes position, proper motion, parallax; (ii) the 9-parameter model, which adds acceleration and jerk terms for the photocenter; and (iii) the 12-parameter model, which consists of a Keplerian photocenter orbit, described by the period $P$, eccentricity $e$, a phase parameter, and four Thiele--Innes constants. All three models also take into account the pseudocolor offset as an additional parameter.

To quantify the significance of a binary signal we deliberately bypass the 7-parameter acceleration-only stage and test the single-star model directly against the 9-parameter one. This is done for two reasons: First, in the Gaia NSS processing convention, the acceleration terms are never fitted in isolation but always together with the jerk terms; the 9-parameter model, which spans the same term space, is therefore the homogeneous polynomial against which the single-star model is tested. Second, the question the test addresses is detection, i.e., whether the source deviates from single-star motion at all, rather than discrimination between acceleration-only and acceleration + jerk parameterizations, which is a secondary distinction.

Based on the cascade, model selection then proceeds as follows. A more complex model is accepted only when its nested $F$-test against the 5-parameter solution (9 vs 5 for the acceleration model, 12 vs 5 for the orbital model) yields a bootstrap $p$-value below $\alpha = 10^{-3}$ (see Section\,\ref{sec:epoch-sig}). We calibrate the significance empirically rather than relying on the analytic $F$ distribution. The 12-parameter orbital model is not nested within the 9-parameter acceleration + jerk model, so when both are significant we use the Bayesian Information Criterion (BIC) only to choose between the two. When no test is significant, the star keeps its 5-parameter solution.

For the 12-parameter model, the orbit search covers periods from 1 to 10\,000 d on a grid uniform in frequency, with spacing $\Delta f$ = 1/(5$T$), where $T$ is the time span of the DR4 data. We choose an upper bound that is $\approx5T$ for two reasons: (i) while binary orbit detection sensitivity drops beyond $T$, a small fraction can still be meaningfully recovered up to $P\approx10^4$\,d as we find in our mock population tests (Section\,\ref{sec:mock}, Figure\,\ref{fig:dr4_recovery}), albeit with much looser constraints; and (ii) for long-period binaries that prefer 9-parameter fits based on BIC, we can still inspect their tentative best-fit 12-parameter solutions (see Appendix\,\ref{app:9par}).
We thus have a total of about 9\,500 trial frequencies. Above 10 d, each frequency is evaluated on a grid of 49 ($e$, phase) cells. Applying the same grid down to 1 d would make the search about nine times more expensive. Below 10 d we therefore search circular orbits only ($e = 0$), absorbing the phase term in the Thiele--Innes constants.
This is physically motivated: WR binaries with $P < 10$\,d are likely to be tidally circularized, and every short-period literature orbit in our sample has $e < 0.1$. The deepest minima in both period ranges (above and below 10 d) are then refined with a Nelder--Mead optimization in (ln $P$, $e$, phase) with $e$ left free. This lets the circular solutions below 10 d become eccentric if the data require it. Given most of our sample is located a few kpc away, short-period WR binaries are not expected to show detectable photocenter motion. Nevertheless, the demonstration of an astrometric orbit fit for Cygnus X-1 \citep[$P\approx$ 5.6 d, $d\approx2$~kpc;][]{Arenou2026} prompted our choice of 1 d as a lower bound for the $P$ grid.

\subsection{Significance and robustness}
\label{sec:epoch-sig}

We estimate the significance of each model comparison from a residual bootstrap rather than from the analytic $F$ distribution, since it does not account for the large number of trial periods in the orbit search, or for non-Gaussian errors in the epoch astrometry. For each star, we take the residuals of the 5-parameter fit, resample them with replacement, and add them to the 5-parameter model. Each resampled dataset is then analyzed exactly like the real data: both $F$-tests are repeated, including the full $1-10\,000$ d orbit search.  
The number of bootstrap sets is decided adaptively. We start with 100 sets per star and increase to 1\,000 when any $p$-value is at or below 0.02. When a $p$-value that decides the final model lies between $\alpha$ and 0.005, we increase to 10\,000 sets. This last step was applied only where a $p$-value crossing $\alpha$ would change the selected model. With $\alpha$ = 0.001 and 276 stars, we expect about 0.3 false positives per test.

Some signals are driven by a single visit rather than repeated across the baseline. Here, a visit is a group of transits separated from the next group by a gap of more than 4 d. The bootstrap can miss these because they come from a localized artifact, such as a bad epoch, a transient neighbor or a scan-angle effect. To catch them, we ran a leave-one-visit-out (LOVO) test on every star whose bootstrap-selected model was more complex than the 5-parameter one. We dropped each visit in turn, repeated all the tests, and adopted the worst (largest) $p$-value in place of the bootstrap value. We also recorded each visit's share of the $\chi^2$ improvement and the fraction of drops that keep the period within 10\,\% for 12-parameter fits. LOVO removed seven stars that the bootstrap alone had accepted, either as orbits or as accelerations. Most were $e\approx0.99$, short-period solutions or signals that fell just above $\alpha$ once one visit was removed (e.g. WR 94-4, 98, 115-1). The final classification of the 276 stars is 246 showing a single-star-like signal, 14 acceleration + jerk, and 16 orbital solutions.

\subsection{Validating the orbital solutions}

Passing the significance tests shows that an orbit-like signal is present, but not that the fitted orbit is reliable or that its cause is a companion. We therefore validate the 16 orbital solutions in three ways. First, we run a wild visit-cluster bootstrap on each of them. Each of the 500 draws flips the sign of all residuals within a visit together, using one random $\pm1$ per visit. Before the bootstrap, transits flagged as multi-peak or blended were removed, and the excess noise was re-estimated so that the 12-parameter fit has reduced chi-squared $\chi^2_{\rm red}$ = 1. Every draw repeats the full 1 to 10\,000 d orbit search. This tests both the uncertainty of the orbital elements and the uniqueness of the period. Second, we check each period against {\it Gaia}'s scanning-law alias periods for that star \citep{2023Holl}, the scan-angle and neighbor diagnostics, and the plausibility of the implied mass function. Third, we cross-match with published spectroscopic and photometric periods. Our orbits for WR~25, 70, 133, 138, and 141 independently recover their published periods. We thus report 12 targets as confirmed binaries or strong candidates, listed in Table\,\ref{tab:12par}. The orbit orientations are provided in Table\,\ref{tab:12par_angles}.

Four solutions fail one or more of these checks and are flagged. WR~14 falls on a scanning-law alias. WR~148-1 has $P = 2.2$\,d, exactly half its 4.43 d eclipse period \citep{2024Marin}, so the photocenter motion is most likely caused by the eclipses rather than by orbital motion. WR~68a and 98a sit at the $e$ = 0.99 boundary with implausibly large mass functions. For WR 98a, however, the period does match its 1.54-yr dust-formation cycle \citep{1999Monnier,2003Williams}. The four flagged candidates and their best-fit parameters are summarized in Table\,\ref{tab:12par_flagged}.

\begin{figure*}
    \centering
    \includegraphics[trim={0cm 0cm 0cm 0cm}, clip,width=0.99\linewidth]{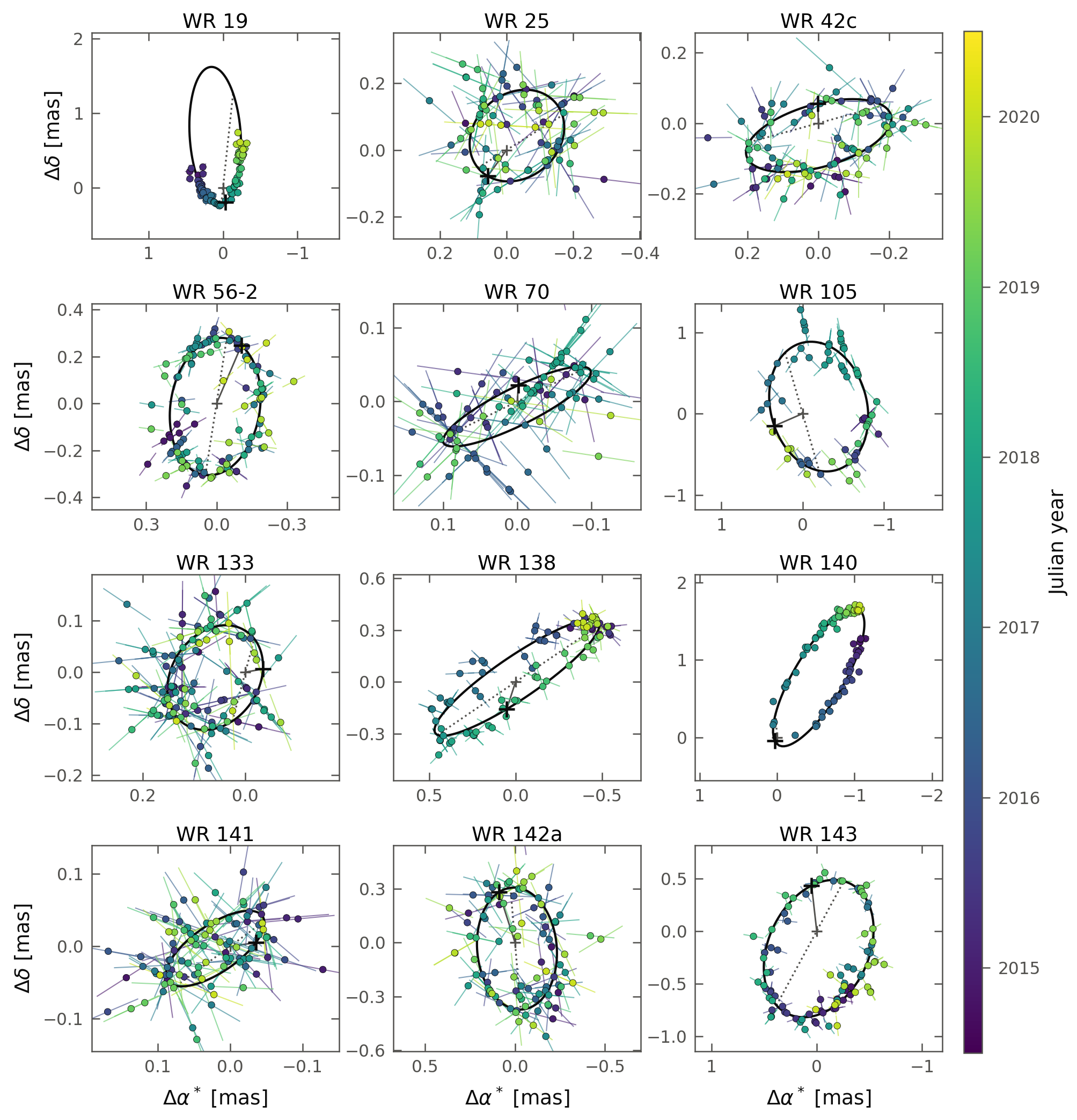}
    \caption{Photocenter orbits of the 12 WR stars with reliable 12-parameter solutions. The black curve in each panel is the best-fit orbit in $\Delta\alpha^*$ and $\Delta\delta$ relative to the barycenter (small grey +). Each point is one {\it Gaia} transit, plotted at the model position for its epoch and shifted along the scan direction by its along-scan residual. Points are colored by epoch. The dotted line marks the line of nodes, and the thin solid line connects the barycenter to periastron (large black +). The orbit for WR~19 uses a period at the upper bound of 10\,000 d since it is not constrained. }
    \label{fig:bin-orb}
\end{figure*}

\subsection{Comparison with {\it Gaia} DR4}

We verify that our data handling and 5-parameter model reproduce the published DR4 single-star solutions. We fitted the 5-parameter (plus pseudocolor) model to each star in three independent ways. The first uses the \texttt{gaia-supdate} package\footnote{\url{https://github.com/esa/gaia-supdate}}, the second fits the individual CCD measurements with the DR4 conventions, and the third is the transit-binned fit used by our cascade. All three were compared with the DR4 \texttt{gaia\_source} solution. WR 56-2 and 70 are excluded from this comparison because their published astrometry comes from their NSS solutions. For every other star, the differences in position, proper motion, parallax and pseudocolor are at most 0.026$\sigma$. 
Our $\chi^2$ matches \texttt{astrometric\_chi2\_al} to a median of $3\times10^{-6}$ (worst case 0.24\%). The cascade's starting point is therefore numerically equivalent to the DR4 single-star solution. For the 246 stars whose final model is the 5-parameter one, our parallaxes equal the DR4 values to within 0.02$\sigma$.

We also compare our results for the four stars published in the NSS catalog with their DR4 solutions. Three are two-body orbits (WR~56-2, 70, and 143), and one is an acceleration solution of the \texttt{JerkColour} type (WR~93). Our cascade recovers all four with the same model class: 12-parameter orbits for the three orbital sources and a 9-parameter solution for WR 93. Contrasting our bootstrap uncertainties with the published values from DR4, all orbital elements and the parallax agree within 1$\sigma$ for all three orbits. The largest eccentricity difference is for WR 143 ($0.28\pm 0.04$ vs $0.22 \pm 0.05$). The photocenter semi-major axes agree within about 10\%, and the parallaxes within 0.02 mas. For WR 93, our acceleration and jerk components agree with the DR4 values within 0.3$\sigma$. An extensive comparison is provided in Table\,\ref{tab:nss}. The differences between our and DR4 results reflect processing choices: DR4 fits its own astrometric jitter and may reject one outlier transit, and its orbital model has no chromaticity term \citep{Arenou2026}, whereas ours fits the pseudocolor. The NSS solutions were not used as input at any stage, so their recovery is an independent end-to-end validation of our astrometric binary-search pipeline.

\section{Mock populations}
\label{sec:mock}

To model the Galactic WR population, we adopt the solar-metallicity binary population synthesized using \posydon\ \texttt{v2.2.8}\footnote{Available on \href{https://github.com/POSYDON-code/POSYDON/releases/tag/v2.2.8}{Github}} \citep{2023Fragos,2025Andrews} by \citet{2026Briel}.
For our fiducial population, we take an initial binary fraction of unity ($f_{\rm bin,ini}=1$), initial orbital periods from 0.75 -- 10\,000 d\footnote{This is extended from the 6\,000 d in \citet{2026Briel}.} that are weighted to a period distribution flat in $\log_{10}(P)$, a Kroupa initial mass function \citep{2001Kroupa}, and a flat mass-ratio distribution. WR phases of either star are identified along each binary's evolutionary history with the wind optical-depth classification of $\tau>1.5$ \citep{2026Briel}. We also explore multiple variations of the fiducial set.

While the fiducial population assumes circular orbits both at zero-age main sequence and after interaction, observed WR binaries show a wide range of eccentricities. We thus consider a variation where we retain all binary properties but draw the eccentricities from a uniform distribution between 0 -- 0.9 (V1). Another variation is lowering $f_{\rm bin,ini}$ to 0.5 while keeping everything else identical to the fiducial set (V2).
Additionally, we explore the WR populations using i) a lower threshold $\tau > 0.5$, to include thinner-wind stripped stars, mostly WNE stars in binaries, with $f_{\rm bin,ini} = 1$ and 0.5 (V3 and V4, respectively), and ii) drop the requirement that WR stars have stopped burning hydrogen to include luminous, hydrogen-rich stars still burning hydrogen in their cores, which make up 20--28\% of its WRs, also with $f_{\rm bin,ini} = 1$ and 0.5 (V5 and V6, respectively).

For sub-type classification, WNL stars have a surface hydrogen mass fraction $0.05 < X \leq 0.5$ and are no longer core-hydrogen burning, while WNE and WC stars have $X \leq 0.05$.
We exclude binaries that are undergoing Roche lobe overflow or are in contact.
Additionally, we exclude WRs cooler than 25\,kK and those that fail during the evolution in \posydon. The 25\,kK cut is used since stars cooler than this would likely not be spectroscopically classified as WR, and are also not included in the PoWR model grid used in Sect.\,\ref{sec:modelphot}.
Each WR phase is weighted by the population's underlying mass and its duration, giving the expected number of systems per $M_\odot\,{\rm yr}^{-1}$ of constant star formation.
Since the populations from \citet{2026Briel} only contain initial binaries, we add single stars to vary the binary fraction ($f_{\rm bin,ini}$), for which we use the primaries of long-period \posydon\ binaries that never interacted.
We weight them to the chosen $f_{\rm bin,ini}$ using the same Kroupa initial mass function \citep{2001Kroupa} as the \posydon\ population. Singles and binaries are normalized per unit total stellar mass formed.
Initial binary fractions of $f_{\rm bin,ini}$ = 1 and 0.5 are explored across the different variations.

\begin{table*}
\centering
\caption{Assumptions for the mock WR population, the variations explored in this work, and the companions of the drawn WRs.}
\label{tab:mock_populations}
\begin{tabular}{lcccc|ccccc}
\hline\hline
 & \multicolumn{2}{c}{Initial conditions} & \multicolumn{2}{c|}{WR classification} & \multicolumn{5}{c}{Companion type (per 276 WRs)} \\
Set & $f_{\rm bin,ini}$ & $e$ & $\tau$ & H-burning WNL & MS & BH & WR & Other & Single \\
\hline
Fiducial & 1 & \posydon\ & $>1.5$ & Excluded & $158.0 \pm 9.3$ & $43.0 \pm 5.9$ & $11.1 \pm 3.6$ & $6.1 \pm 2.3$ & $57.8 \pm 6.8$ \\
\hline
V1 & 1 & \textbf{\boldmath $\mathcal{U}(0, 0.9)$} & $>1.5$ & Excluded & $157.9 \pm 9.4$ & $43.4 \pm 6.1$ & $11.1 \pm 3.6$ & $6.1 \pm 2.3$ & $57.6 \pm 6.8$ \\
V2 & \textbf{0.5} & \posydon\ & $>1.5$ & Excluded & $97.1 \pm 8.6$ & $26.3 \pm 4.0$ & $6.7 \pm 2.9$ & $3.8 \pm 1.6$ & $142.1 \pm 8.8$ \\
V3 & 1 & \posydon\ & \textbf{\boldmath $>0.5$} & Excluded & $180.7 \pm 6.7$ & $40.4 \pm 5.6$ & $8.6 \pm 2.2$ & $4.8 \pm 2.2$ & $41.4 \pm 6.6$ \\
V4 & \textbf{0.5} & \posydon\ & \textbf{\boldmath $>0.5$} & Excluded & $123.9 \pm 7.2$ & $28.9 \pm 4.5$ & $5.1 \pm 2.4$ & $3.6 \pm 2.1$ & $114.6 \pm 7.1$ \\
V5 & 1 & \posydon\ & \textbf{\boldmath $>0.5$} & \textbf{Included} & $186.6 \pm 6.1$ & $35.0 \pm 4.9$ & $16.3 \pm 4.3$ & $2.9 \pm 1.7$ & $35.3 \pm 4.4$ \\
V6 & \textbf{0.5} & \posydon\ & \textbf{\boldmath $>0.5$} & \textbf{Included} & $117.7 \pm 8.4$ & $21.5 \pm 4.5$ & $10.3 \pm 3.2$ & $2.5 \pm 1.3$ & $124.0 \pm 8.4$ \\
\hline
\end{tabular}
\tablefoot{Companion numbers are the mean and standard deviation per realization of 276 WRs (50 realizations). Other: post-MS H-rich, stripped He and NS companions. Single: WRs not in a binary (single at birth, merger products, and disrupted systems). Values that differ from the fiducial set are in bold.}
\end{table*}

\subsection{Modeling photometric properties}
\label{sec:modelphot}

To place the mock systems at the observed WR locations, we need their absolute magnitudes in the {\it Gaia} $G$ and the $K$s bands, where the latter is used to derive the extinction (see Section\,\ref{sec:mock-plac}). We compute these from the PoWR model-atmosphere grids for Galactic WR stars \citep{2004Hamann,2012Sander,2015Todt}. Each grid spectral energy distribution (SED) is folded with the {\it Gaia} $G$ passband and the 2MASS $K$s passband to give a bolometric correction. For fixed surface abundances, models with the same stellar temperature T$_*$ and transformed radius R$_{\rm t}$ have approximately the same normalized spectrum \citep{1989Schmutz}. The bolometric correction can therefore be written as BC(T$_*$, R$_{\rm t}$) and applied at any luminosity. For each model WR, we compute R$_{\rm t}$ from its \posydon\ radius and mass-loss rate and the wind terminal velocity similar to \citet{2026Briel}, which
is adapted from \citet{2022Pauli}, so the photometry uses the same wind as the WR classification. We then interpolate in the grid matching its subtype. WNE stars use the hydrogen-free WN grid and WC stars use the WC grid, with clumping factors of 4 and 10 as in the respective grids. WNL stars are interpolated between the grids with $X_{\rm H}$ = 0.2 and 0.5 according to their surface hydrogen abundance, and those hotter than the WNL grids (T$_* > 100$\,kK) use the WNE grid.

For WRs in binaries, the companions are treated according to their type. Main-sequence and other hydrogen-rich stars take bolometric corrections from the PoWR OB-star grid \citep{2026Pauli} as a function of effective temperature and surface gravity. MIST bolometric corrections are used outside that grid \citep{2016Choi}. Stripped helium stars and WR companions use the WR grids according to their surface composition. The weak-wind stripped stars are represented by the thinnest-wind PoWR models. Black holes, neutron stars and white dwarfs are taken to be dark. Summing the two components gives the total $G$ magnitude of each system and the $G$-band flux ratio of the fainter to the brighter star. The flux ratio and mass ratio together dictate the photocenter orbit for each binary.

\subsection{Placement in the Galaxy and modeling extinction}
\label{sec:mock-plac}

For each of the 276 WR stars in our sample, we place a mock system at the observed system's location, such that it has the same sky position, distance, and observing conditions.
The distance to each location is $d = 1/\varpi_c$ from the zero-point-corrected DR4 parallax, and we compute the mock system's apparent magnitude, as $G=M_G + 5\,{\rm log}_{10}(d/10\,{\rm pc}) + A_G$.
We use the position, proper motion and parallax of the observed star at that location, such that we only probe the orbital signal.
In each realization, every location receives one system drawn from the mock population with probability proportional to its weight, regardless of the subtype of the real star there.
Binarity is sampled at the population's own WR binary fraction ($f_{\rm bin,WR}$), and the mock system might therefore be a single WR star or a WR binary.
We repeat this process for 50 realizations to account for stochastic variation.

The extinction $A_G$ is measured along each sightline from the real WR star at that location. For 230 dust-free stars, we use the G -- $K$s color excess, $A_G = E(G - K{\rm s})/(1 - A_{K{\rm s}}/A_G)$, with $A_{K{\rm s}}/A_G$ from the \citet{2019Wang} extinction law. Since the intrinsic color of each real star is unknown, we adopt the weighted-median model (G -- $K$s)$_0$ for its class (WN or WC). This affects only the extinction estimate, and the mock placed at that location is drawn independently. For the remaining 46 stars that are dust-forming WC stars whose $K$s flux is likely contaminated by dust emission, we use $A_G = G - {\rm DM} - M_G$, where $M_G$ is the median model absolute magnitude for that class and DM is the distance modulus. The adopted extinctions have a median of $A_G = 4.6$ mag (10--90\%: 1.9--6.9 mag).

We derive these extinctions once, from the baseline $\tau > 1.5$ population (separately for each $f_{\rm bin,ini}$), and use them for every model set. This is justified because extinction is derived for the sightline, while the models provide the intrinsic color (or magnitude) used to convert the observed photometry. Those colors change little between the sets. For WC stars, they agree to within 0.01 mag. For WN stars, the $\tau > 0.5$ populations are 0.2--0.4 mag bluer in G -- $K$s, which would raise $A_G$ along those sightlines by at most about 0.4 mag. That is small compared with the extinctions themselves and with their scatter between sightlines.

\subsection{Simulating epoch astrometry and the model cascade}

Each mock system is simulated as {\it Gaia} would observe the real star at its location. Its signal is a combination of the real star's final-model position, proper motion and parallax as derived from DR4, and the along-scan projection of its photocenter orbit if it is a binary. The mock thus inherits the real star's epochs: its AF CCD observation times, scan angles, parallax factors, and transit grouping. The per-CCD errors are scaled by the ratio of the along-scan precision expected at the mock's and the real star's $G$ magnitudes. The noise is drawn by resampling the real star's normalized residuals from its final model. In DR4, the astrometric excess noise is derived from a single-star fit and partly absorbs any unmodeled orbital motion. We therefore estimate the excess noise DR4 would have reported for each mock. Since AGIS fits a single-star model, this is the real star's noise (without its own orbital or acceleration signal) plus the part of the mock's orbit a single-star fit leaves behind. We compute this with our own AGIS-like single-star fit at the CCD level, do the same for the real star's own data, and scale the real star's DR4 value by the ratio of the two. This cancels most of the difference between our emulation and the actual AGIS solution.

\begin{figure}
    \centering
    \includegraphics[width=\linewidth]{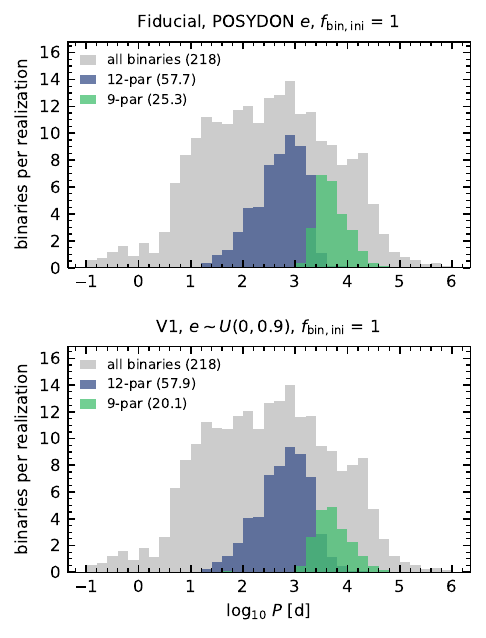}
    \caption{Recovery of the DR4 cascade on two mock populations with the eccentricities from \posydon\ (Fiducial, top) and a flat eccentricity distribution at observation (V1, bottom). The parent binary population is shown in grey, the recovered 12-parameter binaries in blue, and recovered 9-parameter binaries in green.}
    \label{fig:dr4_recovery}
\end{figure}

\begin{table*}
\centering
\caption{Recovered astrometric solutions for the real WRs and mock populations at the 276 locations.}
\label{tab:mock_summary}
\begin{tabular}{lcccccc}
\hline\hline
Set & $f_\mathrm{bin,WR}$ & 5-par & 9-par & 12-par & WN & WC \\
\hline
Real & -- & 246 & 14 & 16* & 166 & 110 \\
\hline
Fiducial & 0.79 & $193.0 \pm 5.8$ & $25.3 \pm 4.7$ & $57.8 \pm 6.8$ & $196.4 \pm 7.2$ & $79.6 \pm 7.2$ \\
V1 & 0.79 & $198.0 \pm 5.2$ & $20.1 \pm 3.4$ & $58.0 \pm 5.9$ & $196.3 \pm 7.2$ & $79.7 \pm 7.2$ \\
V2 & 0.49 & $227.0 \pm 6.6$ & $14.8 \pm 4.1$ & $34.2 \pm 5.6$ & $193.5 \pm 7.6$ & $82.5 \pm 7.6$ \\
V3 & 0.85 & $198.0 \pm 8.3$ & $18.8 \pm 4.2$ & $59.1 \pm 7.5$ & $221.4 \pm 5.8$ & $54.6 \pm 5.8$ \\
V4 & 0.58 & $220.6 \pm 5.7$ & $14.2 \pm 3.1$ & $41.2 \pm 5.1$ & $212.6 \pm 6.4$ & $63.4 \pm 6.4$ \\
V5 & 0.87 & $200.7 \pm 7.9$ & $20.1 \pm 4.1$ & $55.2 \pm 7.4$ & $234.0 \pm 5.6$ & $42.0 \pm 5.6$ \\
V6 & 0.55 & $228.2 \pm 6.4$ & $12.7 \pm 3.4$ & $35.1 \pm 5.1$ & $231.3 \pm 4.9$ & $44.7 \pm 4.9$ \\
\hline
\end{tabular}
\tablefoot{The mock sets are defined in Table~\ref{tab:mock_populations}. Mock values are the mean and standard deviation over 50 realizations. $f_\mathrm{bin,WR}$ is the binary fraction of drawn WRs. For real subtypes, transitional WN/WC stars count half to each class, WO stars count as WC. *Includes the four flagged solutions.}
\end{table*}

For each model set and binary fraction, we generate 50 realizations of the 276 locations. Since every real star passed the parallax cut ($\varpi_c/\sqrt{\sigma_{\varpi_c}^2 + 0.007^2} \geq 5$), we require each mock to also pass it. A mock that fails the cut at its location is replaced by a new draw from the population at the same location. The cut uses the mock's true parallax and expected uncertainty. Each location, including distant and heavily reddened ones, therefore keeps a mock drawn from the population conditioned on being observable there. Between 6\% and 15\% of the original draws are replaced, mostly intrinsically faint stars at distant, reddened locations. All mocks are then analyzed with the same pipeline as the real stars, as described in Section~\ref{sec:epoch}.

Figure\,\ref{fig:dr4_recovery} shows the orbital period distribution for the full binary population and the subset recovered as 9- and 12-parameter fits for our fiducial population and the flat eccentricity variant V1. Table~\ref{tab:mock_summary} summarizes the results for all mock population sets. For each set, we list the number of locations whose final model is the 5-, 9- or 12-parameter solution, all as the mean and standard deviation over the 50 realizations. We compare these numbers with the real population in Sect.~\ref{sec:discussion}.

The number of WN and WC stars are also provided in Table~\ref{tab:mock_summary} for reference, and in general show a deficit of WC stars in all mock populations when compared to the real sample. This is likely the combined result of model assumptions in \posydon\ and the subtype classification method, since our observed sample is not biased by subtype. We do not explore this discrepancy further in this study, and only test the inclusion/exclusion of H-burning WRs in the next section.

\section{Discussion}
\label{sec:discussion}

\subsection{Binary detection and limitations}

With 12 reliable + four flagged 12-parameter fits and 14 9-parameter fits, we detect binary signals in a total of 30 WRs in our sample. This includes several known long-period binaries from the literature, short-period binaries that might be in hierarchical triples, and newly discovered binaries. The sensitivity of our binary search is set mainly by the DR4 time span of $\approx 2000$\,d and by the size of the photocenter orbit compared with the per-transit noise. Of the 13 literature binaries in the sample with $P > 100$\,d, seven receive a 12-parameter solution and three receive a 9-parameter solution. 
The three binaries that we miss entirely are WR~77t \citep{2019Williams}, WR~112 \citep{2020aLau} and WR~48a \citep{2012Williams}. All three are dusty WC8--9 stars whose periods come from dust-formation episodes rather than orbits. For WR~112 (19.4\,yr) and 48a (32.5\,yr), the period far exceeds the time span, and the 1.26\,yr period of WR~77t is tentative. They are also among the fainter stars in the sample ($G = 13.8-15.2$). 
We report a flagged 12-parameter solution for WR 98a, a dusty WR star accompanied by a pinwheel nebula \citep{1999Monnier}. While the right period is recovered, the orbital solution is unphysical, and we attribute this to the complex spatial structure of the system (see Appendix\,\ref{app:12par-flagged}).

Below 100\,d, our detections are rare, although most known WR binaries lie in this range \citep{2001vanderHucht}. The only binary orbit that we recover in this range is for WR~141 \citep[21.7\,d,][]{1998Marchenko}. Among the flagged 12-parameter solutions, the 2.2\,d period of WR~148-1 is half of its eclipse period \citep{2024Marin}, while that of WR~14 coincides with a {\it Gaia} scanning alias \citep{2023Holl}. Some short-period binaries also receive a 9-parameter solution, hinting at the presence of an outer companion (e.g. WR 21, see Appendix\,\ref{app:9par}).

One limitation of our survey and model comparison lies in the selection of WRs with reliable epoch astrometry, which excludes WRs in crowded regions (often in clusters). However, we note in Section\,\ref{sec:sample} that the global WR subtype ratio is still retained, and no significant bias related to binarity is expected either. We also do not account separately for dust-producing WRs in our mock populations. While dust emission is expected to be minimal in the $G$-band, the occurrence of dust eclipses can dim WR stars by more than a factor two in brightness \citep{2014Williams}. Nevertheless, seven dust-producing WRs in our sample receive 9- or 12-parameter solutions, and they are not underrepresented among the detected binaries.

\subsection{Comparing the observed and model populations}
\label{sec:disc-2}

Our sample selection, focused on reliable parallax measurements and epoch astrometry, was designed to enable synthesis of corresponding mock populations that can be compared directly with observations. While we do not consider populations at the subtype level, the WR binary population can be assessed as a whole to test model assumptions in \posydon. 

\subsubsection{Number of detected WR binaries}\label{sec:disc-bin}
\begin{figure}
    \centering
    \includegraphics[width=\linewidth]{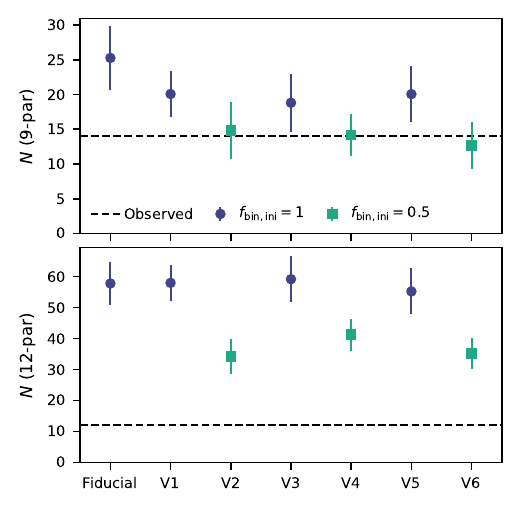}
    \caption{Predicted number of WR binaries detected by {\it Gaia} DR4 astrometry for our Fiducial \posydon\ population and for various parameter variations (V1--V6; see Table~\ref{tab:mock_populations}), compared with the observed systems.}
    \label{fig:scatter-comp}
\end{figure}

Figure~\ref{fig:scatter-comp} compares the number of observed binaries with 9- and 12-parameter solutions with all mock populations.

Our fiducial mock population has a mean of 218 WR binaries per realization, of which, the model cascade recovers 58 with 12-parameter solutions (see Figure\,\ref{fig:dr4_recovery} and Table\,\ref{tab:mock_summary}).
While the majority of systems are recovered around ${\rm log}_{10}\,P\approx2.8-3$, binary solutions are also found for systems with periods as short as 10 days in rare cases.
Furthermore, we find that an additional $\approx25$ binaries are detected as 9-parameter solutions, almost all of them with $P>2000$\,d.
The bottom panel of Figure\,\ref{fig:dr4_recovery}, which corresponds to the V1 variation, shows that the 9-parameter contribution is slightly sensitive to the assumed eccentricity distribution.
The 12-parameter subset, however, is mostly unaffected. 
All variations with $f_{\rm bin,ini}=0.5$ show a decrease in 9- and 12-parameter solutions as expected, although the lowest number of 12-parameter fits is still 34 binaries (V2).

In our observed sample, we find only 12 systems with reliable 12-parameter solutions (16 including the flagged solutions), nearly a factor five lower than the 58 predicted from the fiducial mock population.
A decrease in the initial binary fraction to $f_{\rm bin,ini}=0.5$ is also insufficient to overcome the discrepancy between observations and the mock populations. Moreover, WR progenitors have a much higher binary fraction \citep{2012Sana,2014Kobulnicky,2014Sana}, and the $f_{\rm bin,ini}=0.5$ variations represent a lower limit. As shown in Figure\,\ref{fig:scatter-comp}, all mock population variations, regardless of $f_{\rm bin,ini}$ and WR classification, significantly over-predict the number of binaries with 12-parameter solutions.

The discrepancy confirms the initial findings of \citet{2024Deshmukh} of a dearth of WR binaries in the range of 100--100\,000 days, i.e.\ the range probed by long-baseline optical interferometry with VLTI and partially by {\it Gaia}. Three scenarios can be envisioned: the primary star does not become a WR star, the system  forms a WR binary with a period outside the range of VLTI or {\it Gaia}, or the binary does not survive its earlier evolution, either forming a merger or being disrupted.  Mergers, which can produce single rather than binary WR stars \citep{Ivanova2026}, would occur more frequently if mass transfer is less stable than assumed in current population synthesis models \citep[e.g.][]{2026Xing}. 
Alternatively, the binary may be disrupted after the formation of the WR star. In principle, the WR star could be ejected upon core-collapse of its companion (the mass accretor), but models in this mass range do not favor this scenario \citep{1994Pols, Burkhardt2026}. However,
\citet{Xu2026a} showed that WR stars may also become unbound through mass-ejection-driven orbital evolution. In their models, strong episodic mass loss widens the orbit of the WR progenitor and can eventually disrupt the system, depending on its initial configuration.
This would also produce more single WR stars, most of them with walkaway ($\lesssim$ 25~\kms) rather than runaway velocities. 

Another possibility is that the donor is not fully stripped and keeps a small but significant hydrogen envelope. Such a star becomes a blue supergiant instead of a WR star \citep{2020Klencki}.
This effect depends strongly on the internal stellar physics \citep{2020Klencki}, the metallicity, and likely the assumed wind strength \citep{2026Briel}.
\citet{2026Xing} also find that a reduction in the stellar wind strength is insufficient to explain the lack of long-period WR binaries. These mechanisms are not mutually exclusive, and our results cannot yet tell which of them dominates. Characterizing the companion properties in WR binaries can provide additional insights on their formation.

\subsubsection{Distribution of orbital periods}

\begin{figure}
    \centering
    \includegraphics[width=\linewidth]{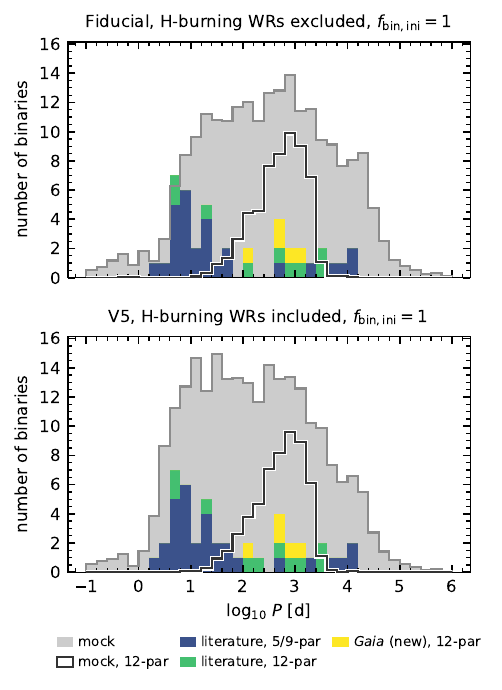}
    \caption{Orbital periods of the observed WR binaries compared with two mock populations (fiducial and V5). The grey histogram shows all mock binaries averaged over 50 realizations of the 276-star sample, the black outline shows the mock binaries that our cascade recovers with a 12-parameter orbital solution, and the stacked bars show observed binaries. Binaries with a literature period that we fit at 5 or 9 parameters, or which have flagged 12-parameter fits are shown in indigo, binaries with a literature period that we reliably recover at 12 parameters are shown in green, and new reliable 12-parameter orbits with no literature period are shown in yellow. The four massive core-H-burning WRs (WR 20a, 21a, 22 and 25) are left out of the observed sample when comparing with the fiducial set, and included when comparing with the V5 set.}
    \label{fig:model-comp}
\end{figure}

Figure\,\ref{fig:model-comp} compares the orbital periods of the observed binaries with the mock populations, highlighting again the discrepancies between the theoretical predictions and the {\it Gaia} DR4 detection rate in the period range of 100 to 2000~d. The top panel shows the fiducial model, against which we compare the observed sample without the four massive, likely core-H-burning WRs (WR 20a, 21a, 22, and 25), since such stars are excluded from the fiducial classification. The bottom panel shows V5, which also includes thin-wind ($0.5 < \tau < 1.5$) and H-burning WNL stars, against the full observed sample. Including these stars adds mostly short-period binaries, but leaves the predicted 12- and 9-parameter detections almost unchanged (55 and 20, vs.\ 58 and 25, Table\,\ref{tab:mock_summary}). In the observed sample, removing the H-burning WRs removes only one 12-parameter system (WR 25). The discrepancy therefore does not depend on how H-burning and thin-wind WRs are treated.

Below $\approx30$\,d, {\it Gaia} recovers fewer than one mock binary per realization. All 24 observed binaries in this range are known from spectroscopic observations, and the mock prediction is not necessarily in strong tension with the spectroscopic detections given typical incompleteness of spectroscopic surveys \citep[e.g., ][]{2001vanderHucht,kd3}.

The 9-parameter solutions of the observed and mock populations are in closer agreement when compared to 12-parameter ones (see Figure\,\ref{fig:scatter-comp}). We find a total of 14, against 13--25 predicted across the different mock populations. In the models, 9- and 12-parameter detections probe different populations based on \citet{2026Briel}. On one hand, almost all mock 9-parameter systems have $P > 2000$\,d, where the WR forms largely through its own winds without prior mass transfer. On the other hand, most of the 12-parameter systems have $200 < P < 2000$\,d and are products of Case B mass transfer. The deficit from observations is thus concentrated in the predicted post-interaction systems.

Three of the observed 9-parameter stars (WR 21, 148, 153) have literature periods below 10\,d, too short for the known orbit to produce a detectable acceleration. Their 9-parameter solutions possibly trace motion due to an outer companion. The number of genuinely wide binaries within the 9-parameter subset is therefore lower, but still within a factor of $\approx$2 of the predictions.

As discussed in Sect.\,\ref{sec:disc-bin}, orbital shrinkage during mass transfer may move progenitor binaries in the range \mbox{$2\lesssim \log_{10} P\,{\rm [d]} \lesssim 4$} towards shorter periods ($\log_{10} P/{\rm [d]} \lesssim 1.5$). However, 
Fig.\,\ref{fig:model-comp} does not readily support this scenario.
In this period range, observed binaries originate mainly from spectroscopic surveys. The surveys themselves are not homogeneous, which makes the assessment of completeness in this range challenging. Nevertheless, cross-matching our sample with historic surveys and reports \citep[e.g.][]{Conti1979, Lamontagne1983, 1998Marchenko, Lepine1999,
kd1,kd2,kd3,2009StLouis,2011CheneStLouis,2017Desforges} implies that $\approx 40\%$ of our sample was studied via multi-epoch spectroscopy. At such short periods, probability for binary identification approaches 100\%, even for historic surveys. This implies that the mismatch of roughly factor two between observations and theory observed at $\log_{10} P/{\rm [d]} \lesssim 1.5$ could be explained solely by completeness.  Hence, the data do not allow much room for post-mass transfer shrinkage populating this regime. Our results therefore favor a reduction in the binary fraction among WR stars, potentially through mergers or binary disruptions, as discussed in Sect.\,\ref{sec:disc-bin}.

\section{Conclusions}
\label{sec:conclusions}

We have used {\it Gaia} DR4 epoch astrometry to search for WR binaries. Following a well-established cascade of detection threshold, we find 12 WRs with a reliable 12-parameter solution and 14 with a 9-parameter solution. 
We also computed mock populations based on \posydon\ binary population synthesis. For our fiducial mock population and all its variations, the number of WR binaries that we detect in the {\it Gaia} sensitivity range ($P\approx100-2000$~d) is far below the predictions (e.g., 12 reliable 12-parameter binaries detected {\it vs.}\ 34-59 predicted, depending on the assumed physics).  This discrepancy confirms earlier findings by \citet{2024Deshmukh} of a lack of WR binaries in the VLTI interferometric period range (100--100\,000~days). While the presence of binary progenitors in a suitable period range has been well established \citep[e.g., ][]{2014Sana}, our findings suggest that theory has been over-predicting the number of WR binaries, either because progenitor primaries do not form WR stars (e.g., through insufficient mass-transfer stripping), because  (contrary to expectations) Case~B mass-transfer results in binaries outside the {\it Gaia} detection range, or because the progenitor binaries merge or are disrupted, thus not surviving the Case B interaction phase.

Our results have further implications in the context of gravitational wave (GW) progenitors formed through the isolated binary evolution channel. The WR binary population naturally links, first, to OB + BH binaries, where the BH results from the collapse of the WR star, then to BH + BH/neutron star binaries as a massive companion can also form a compact object. In such a context, the OB + BH phase is an important anchor that encodes BH formation physics \citep{2023Banagiri,2025Willcox} and sets up initial conditions to help model their future evolution as GW sources \citep[e.g.][]{2024Picco,2026Klencki}. 
Under the assumptions of minimal mass loss and natal kicks during BH formation, models predict that most OB + BH binaries descend from Case B mass transfer, with orbital periods peaking around 100--200 days \citep{2020Langer,2025Xu}. Because the orbit is then nearly unchanged by the collapse, the same peak should appear in the WR binary population, as broadly found by \citet{2026Briel}. The observed periods of WR
binaries therefore offer a direct test of these predictions.

As discussed in Section\,\ref{sec:disc-2}, we find a significant lack of WR binaries in the period regime where the post-Case-B peak is predicted. This is expected to yield a proportionately lower number of post-Case-B OB + BH binaries. Indeed, none of the confirmed BH + luminous companion binaries in {\it Gaia} DR4 host a massive star \citep{GaiaCollaboration2026bh}, although a few dozen candidates have been reported by \citet{2026Janssens} that require follow-up observations for confirmation. Characterizing both WR binaries and their OB + BH successors will be crucial to constrain the underlying interaction and BH formation physics, which are key uncertainties in predictions of compact object merger rates \citep{2022Mandel}.

\section*{Data availability}

We use {\it Gaia} Data Release 4 for this work, which is publicly accessible. The full version of Table~\ref{tab:5par} is available at the CDS. All other output tables, the per-star fits, the bootstrap results and the mock catalogs, together with the analysis code, will be made available on Zenodo.

\section*{AI disclosure}

Claude Code was used to help design the analysis code, prepare tables, improve figures, and assist with occasional language editing. The authors checked all code and results, and take full responsibility for the content of this paper.

\begin{acknowledgements}
This research received support from Long term structural funding - Methusalem funding by the Flemish Government (project SOUL, METH/24/012) at KU Leuven. TS acknowledges support from the Israel Science Foundation (ISF) under grant number 0603225041 and from the European Research Council (ERC) under the European Union's Horizon 2020 research and innovation program (grant agreement 101164755/METAL). DP acknowledges financial support from the Research Foundation Flanders (FWO) under grant agreement No. 1256225N.
MMB is supported by the Swiss National Science Foundation (grant awards CRSII5\_213497 and 2000-1-243011). The computations were also performed at the University of Geneva using the Yggdrasil HPC services.
\end{acknowledgements}

\bibliographystyle{aa} 
\bibliography{aanda} 

\begin{appendix}

\section{List of WR binaries}

\begin{table}[H]
\caption{\label{tab:periods}Known and new binaries: period, adopted astrometric solution and reference.}
\centering
\small
\begin{tabular}{lrl>{\raggedright\arraybackslash}p{4.0cm}}
\hline\hline
WR & $P$ [d] & Solution & Reference \\
\hline
9 & 14.3 & 5-par & \citet{1995Niemela} \\
12 & 23.9 & 5-par & \citet{2012Fahed} \\
19 & 3689 & 12-par & \citet{2009Williams} \\
20a & 3.69 & 5-par & \citet{2004Rauw,2004Bonanos} \\
21 & 8.25 & 9-par & \citet{1982Niemela} \\
21a & 31.7 & 5-par & \citet{2008Niemela} \\
22 & 80.3 & 5-par & \citet{1999Schweickhardt} \\
25 & 208 & 12-par & \citet{2026Gosset} \\
29 & 3.16 & 5-par & \citet{2009Gamen} \\
30 & 18.8 & 5-par & \citet{2001vanderHucht} \\
30a & 4.62 & 5-par & \citet{1995Niemela} \\
35a & 41.9 & 5-par & \citet{2014Gamen} \\
42 & 7.89 & 5-par & \citet{1981Davis} \\
42c & 584 & 12-par & this work \\
47 & 6.24 & 5-par & \citet{1990bMoffat} \\
48 & 19.1 & 5-par & \citet{2002Hill} \\
48a & 11871? & 5-par & \citet{2012Williams} \\
56-2 & 515 & 12-par & NSS \\
62a & 9.14 & 5-par & \citet{2013Collado} \\
65 & $\approx$1753 & 9-par & \citet{2015Williams} \\
68a & 5.22 & 12-par* & \citet{2015Collado} \\
70 & 998 & 12-par & \citet{2013Williams}, NSS \\
77n & 5.05 & 5-par & \citet{2011Clark} \\
77t & 460? & 5-par & \citet{2019Williams} \\
79 & 8.89 & 5-par & \citet{1974Seggewiss,1996Lamontagne} \\
97 & 12.6 & 5-par & \citet{1995Niemela} \\
98 & 47.8 & 5-par & \citet{2002Gamen} \\
98a & 562 & 12-par* & \citet{1999Monnier,2003Williams} \\
105 & 1207 & 12-par & this work \\
112 & 7086 & 5-par & \citet{2020Lau} \\
113 & 29.7 & 5-par & \citet{2012David-Uraz} \\
125 & 10272 & 9-par & \citet{2024Richardson} \\
127 & 9.55 & 5-par & \citet{2024Shaposhnikov} \\
133 & 113 & 12-par & \citet{2021Richardson} \\
137 & 4786 & 9-par & \citet{2024bRichardson} \\
138 & 1528 & 12-par & \citet{2013Palate,2024Holdsworth} \\
139 & 4.21 & 5-par & \citet{2023Shaposhnikov} \\
140 & 2895 & 12-par & \citet{2021Thomas} \\
141 & 21.7 & 12-par & \citet{1998Marchenko} \\
142a & 124 & 12-par & this work \\
143 & 888 & 12-par & NSS \\
145 & 22.5 & 5-par & \citet{2009Muntean} \\
148 & 4.31 & 9-par & \citet{2017Munoz} \\
148-1 & 4.43 & 12-par* & \citet{2024Marin} \\
153 & 6.69 & 9-par & \citet{2002Demers} \\
155 & 1.64 & 5-par & \citet{1995Marchenko} \\
\hline
\end{tabular}
\tablefoot{$P$ is the literature period where one exists, else our 12-par period. A ``?'' marks a tentative
period, $\approx$ an approximate one; periods quoted in years are converted to days. * Flagged 12-parameter solutions, listed in Table\,\ref{tab:12par_flagged}.}
\end{table}

\section{Notes on individual systems}

\subsection{Binaries with reliable 12-parameter solutions}
\label{app:12par}

Here, we briefly remark on the binaries with reliable 12-parameter solutions in our sample:

\vspace{5pt}

\textbf{WR 19} is a WC4 + OB colliding-wind binary with an orbital period of $\approx10\,$yr \citep{2009Williams}. It is the only binary with an unconstrained orbital period in our 12-parameter set, and the longer DR5 baseline is likely to fully constrain its astrometric orbit.

\textbf{WR 25} is a hierarchical triple system with a WN6ha + O5 inner binary and an O7 outer companion \citep{2026Gosset,2026bDeshmukh}. Our 12-parameter solution independently recovers the 208~d orbital period of the inner binary within $1\sigma$, likely because the outer companion is 28 mas away from the binary and does not move substantially during the DR4 baseline.

\textbf{WR 42c} is a newly discovered WN5o binary with an orbital period of 584 days. Follow-up spectroscopy/interferometry will help determine the properties of its companion.

\textbf{WR 56-2} is a newly discovered WC9 binary with a 515~d orbital period that was published as part of the DR4 NSS catalog. Follow-up observations with spectroscopy and/or interferometry will help determine the properties of its companion.

\textbf{WR 70} is a WC9vd + B0 binary with a 998~d orbital period that was published as part of the DR4 NSS catalog. It has a literature photometric orbital period of 2.8~yr based on infrared photometric observations \citep{2013Williams}. Complementary spectroscopic observations can potentially enable the determination of its 3D orbit.

\textbf{WR 105} is a newly discovered WN9h binary with an orbital period of  1207 days. Follow-up spectroscopy/interferometry will help determine the properties of its companion.

\textbf{WR 133} is a WN5o + O9 binary with an orbital period of 113~d and a fully constrained 3D orbit from spectroscopy and interferometry \citep{2021Richardson}. The astrometric orbit from DR4 can help refine its binary parameters further.

\textbf{WR 138} is another WN5o + O9 binary with an orbital period of 1528~d and a fully constrained 3D orbit from spectroscopy and interferometry \citep{2024Holdsworth}. The astrometric orbit from DR4 can help refine its binary parameters further.

\textbf{WR 140} is a WC7pd + O4--5 long-period binary with a 2895~d orbital period with a high eccentricity of $e=0.9$ \citep{2021Thomas}. The orbital period being longer than the DR4 baseline results in a less constrained photocenter semi-major axis, but the 12-parameter fit is still preferred by BIC over the 9-parameter fit. Combining epoch astrometry with literature observations can further improve the orbital constraints for the system.

\textbf{WR 141} is a WN5o + O5 binary with an orbital period of 21.7 days based on spectroscopic and polarimetric observations \citep{1998Marchenko}. It is the shortest period binary in our sample with a reliable 12-parameter solution. Our analysis independently (and quite remarkably) recovers the orbital period as well as inclination within $1\sigma$ of the literature values, validating the inclination measurement from polarimetry reported by \citet{1998Marchenko}.

\textbf{WR 142a} is a newly discovered WC8 binary with an orbital period of 124 days. Follow-up spectroscopy/interferometry will help determine the properties of its companion.

\textbf{WR 143} is a WC4 + Be binary with a 888~d orbital period that was published as part of the DR4 NSS catalog. It was identified as a binary candidate based on the Be spectral features and the radial velocity variation of the WR spectral lines \citep{2006Varricatt,kd1}. A detailed analysis will be presented in Van den put et al. (in prep.) using DR4 astrometry and complementary spectroscopic observations.

\subsection{Binaries with flagged 12-parameter solutions}
\label{app:12par-flagged}

Here, we briefly remark on the binaries with flagged 12-parameter solutions in our sample:

\vspace{5pt}

\textbf{WR 14} is a WC7 star classified as a binary candidate. The best-fit orbital period of 91 days is close to the scan-angle alias that {\it Gaia} observations can produce \citep{2023Holl}. Moreover, no companion is detected in interferometric observations \citep{2024Deshmukh}, and spectroscopic observations would be required to confirm or reject this period.

\textbf{WR 68a} is a WN6o + O5.5--6 binary with a 5.22~d orbital period based on spectroscopic observations \citep{2015Collado}. We obtain a 12-parameter solution with an orbital period of 17 days, which is close to a scan-angle alias, and eccentricity at the upper bound of 0.99.

\textbf{WR 98a} is a WC8-9vd star surrounded by a pinwheel nebula and showing periodic infrared variability every 1.54\,yr \citep{1999Monnier,2003Williams}. The best-fit 12-parameter solution successfully recovers a consistent period, but has its eccentricity bound at 0.99 and a photocenter semi-major axis of 7.5 mas that is too large to be feasible. The complex structure of the pinwheel nebula is the likely cause for such a solution.

\textbf{WR 148-1} is a WN6 + O6.5 eclipsing binary with an orbital period of 4.43~d \citep{2024Marin}. Our 12-parameter solution finds an orbital period of 2.215~d, exactly half of the known period. We speculate this to be a possible way for periodic brightness modulation to mimic a binary-like signal in astrometry.

\subsection{Binaries with 9-parameter solutions}
\label{app:9par}

\begin{figure*}
    \centering
    \includegraphics[trim={0cm 0cm 0cm 0cm}, clip,width=0.95\linewidth]{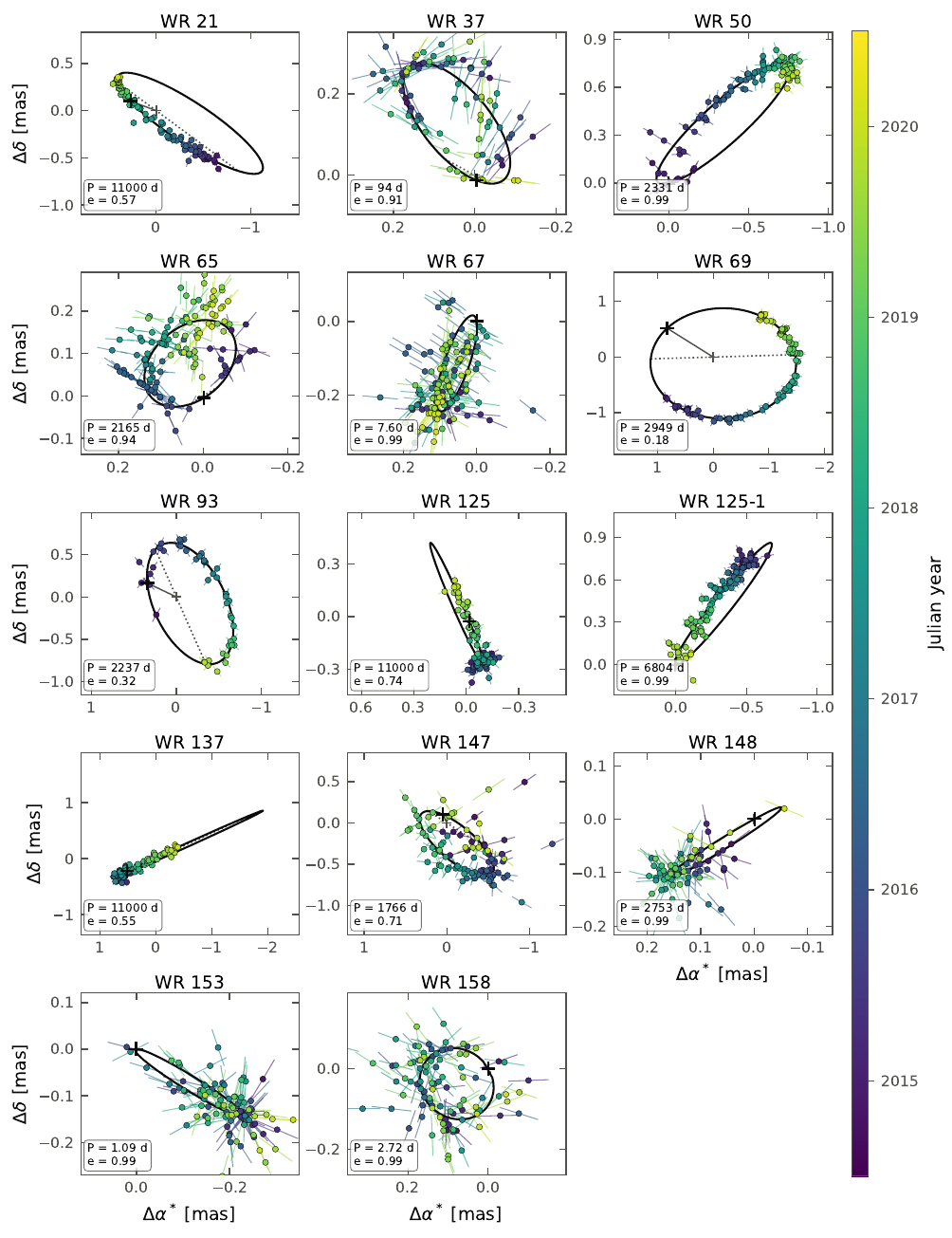}
    \caption{Similar to Figure\,\ref{fig:bin-orb}, but for the 14 stars whose final solution is 9-parameter. Each panel shows that star's best 12-parameter fit from the solution cascade, with its period and eccentricity in the lower left. These orbits are only shown for illustration and require a longer baseline or complementary data to further constrain them.}
    \label{fig:9par-orb}
\end{figure*}

A total of 14 stars in our sample are best described by the 9-parameter model. For all of them the 9 vs 5 $F$-test remains significant after leaving out each visit in turn, so a non-linear photocenter motion is firmly detected. However, none of them qualifies for a Keplerian solution, for one of two reasons: 

(i) In seven stars (WR 21, 50, 65, 69, 93, 125 and 137), both 9- and 12-parameter models are significant against 5-parameter model, but the BIC favors the 9-parameter fit. Nevertheless, 12-parameter fits for all these targets show potentially long-period signals. Best-fitting periods for three of them are bounded at the upper limit of the search ($\approx$11\,000 d, about six times the 5.5-year baseline), and the other four have $P/T = 1.2-1.6$. With incomplete phase coverage, their orbits are strongly degenerate with the proper motion (correlation coefficients of up to 0.99 between the Thiele--Innes constants and the linear terms), and $P$, $e$ and $a_0$ are poorly constrained ($a_0/\sigma_{a_0} = 0.4-3.0$). 
Consequently, the 9-parameter fits are statistically preferred.
Figure\,\ref{fig:9par-orb} shows the best 12-parameter solutions. The arcs traced by the epoch data can look like a clean orbit for these stars, but much of each ellipse is extrapolated. Moreover, many other ellipses with different proper motions fit the data almost as well.

(ii) In the remaining seven stars (WR 37, 67, 125-1, 147, 148, 153 and 158), the orbit fails the significance test once single visits are removed ($p = 0.004-0.51$ after LOVO). Five of these have $e = 0.99$, three with $P < 10$\,d. This is the signature of noise minima in the period search rather than of a physical orbit.  

For all 14 stars, we therefore report only the acceleration + jerk solution and treat them as long-period binary candidates. Their orbits should become measurable with the longer DR5 baseline or with a known spectroscopic period. Below, we provide additional remarks on some of them:

\vspace{5pt}

\textbf{WR 21} is a WN4 + O6 colliding-wind binary \citep{1982Niemela,2023Naze} in the Carina region. The 9-parameter solution hints at an outer companion with a period much longer than the DR4 baseline. Observations with long-baseline interferometry did not detect this potential companion \citep{2024Deshmukh}, and a longer baseline with DR5 will be crucial to better constrain its properties.

\textbf{WR 65} is tentatively classified as WC9d + OB, showing periodic dust emission every $\approx4.8$\,yr \citep{2015Williams}. While this period is covered by the DR4 baseline, the variable dust emission can make it difficult to recover meaningful photocenter orbits. A longer baseline, complementary data from interferometry, and careful consideration of its dust-emission variability will help constrain the binary better.

\textbf{WR 69} is also tentatively classified as WC9d + OB \citep{2000Williams}. A photometric period of 2.29~d was reported by \citet{1998MarchenkoMoffatPhotometry}, hinting at a short-period binary. \citet{2012Fahed} later used spectroscopy to rule out binarity as the source of this variability. The 9-parameter solution suggests it might be another long-period WCd binary, and the longer baseline of DR5 will be instrumental in constraining an orbit for the system.

\textbf{WR 93} is classified as a WC7 + O7--9 binary based on spectroscopic observations \citep{1988Hucht}. The binary components were spatially resolved with long-baseline interferometry at an angular separation of about 14 mas \citep{2024Deshmukh}. Combining {\it Gaia} astrometry with measured relative astrometry can shed more light on the binary orbit.

\textbf{WR 125} is classified as a WC7ed + O9 binary with an orbital period of $\approx28$\,yr inferred from episodic dust emission \citep{2024Richardson}. Exceeding the DR4 baseline by over five times, the long period results in an orbital arc best fit by a 9-parameter model. The longer baseline of DR5 and complementary observations will be key in constraining the orbit of the system.

\textbf{WR 137} is a WC7d + O9e binary with an orbital period of $\approx13$\,yr \citep{2001WilliamsDust}. It is studied in great detail with spectroscopy and interferometry by \citet{2024bRichardson}, who notably report a binary inclination of $\approx97^\circ$. The long period and high inclination thus explain the 9-parameter fit for WR 137.

\textbf{WR 147} is a WN8 + B0 colliding-wind binary that is a double radio source, where the B0 star is spatially resolved at a separation of 0.6'' \citep{1989Moran,1997Williams}. The DR4 epoch astrometry for WR 147 is subsequently dominated by multi-peak flags, and the 9-parameter signal might be a by-product of the same. We encourage tailored analysis of the system with DR4 and complementary data.

\textbf{WR 153} is a quadruple system with a WN6o/WCE + O3--6 binary in a 6.69~d orbit and a B0 + B1 binary in a 3.47~d orbit \citep{2002Demers}. The 9-parameter solution hints at a long period outer orbit for the two binaries around each other, although additional observations would be necessary to establish such an orbit.

\section{Astrometric cascade results}

\begin{sidewaystable*}
\caption{\label{tab:12par}Stars whose adopted model is a reliable photocenter orbit (12-parameter).}
\centering
\scriptsize
\setlength{\tabcolsep}{1.9pt}
\renewcommand{\arraystretch}{1.3}
\begin{tabular}{lllcccccccccccl>{\raggedright\arraybackslash}p{3.2cm}}
\hline\hline
WR & SpType & Gaia DR4 ID & $G$ & $\varpi_\mathrm{c,DR4}$ & $\varpi_\mathrm{c}$ & $d$ & $\chi^2_\mathrm{red}$ 5$\to$12 & RUWE & $P$ & $e$ & $a_0$ & $i$ & $f(M)$ & Label & Notes \\
 &  &  & (mag) & (mas) & (mas) & (kpc) &  &  & (d) &  & (mas) & (deg) & (M$_\odot$) &  &  \\
\hline
19 & WC4 & 5258557987863082624 & $12.40$ & $0.217\pm0.012$ & $0.203\pm0.012$ & $4.92^{+0.31}_{-0.27}$ & $7.73\to1.11$ & $1.81$ & $>2300$ & $0.782^{+0.013}_{-0.455}$ & $0.97^{+0.16}_{-0.64}$ & $57.4^{+9.6}_{-2.7}$ & -- & strong & $P_\mathrm{lit}=3689$\,d [16]; $P>1.5T$; $a_0/\sigma<3$ \\
25 & (WN6ha+O)+O & 5350357519345171200 & $7.82$ & $0.412\pm0.014$ & $0.418\pm0.021$ & $2.39^{+0.12}_{-0.11}$ & $4.13\to2.07$ & $1.25$ & $210.1^{+2.1}_{-2.5}$ & $0.354^{+0.636}_{-0.065}$ & $0.15$\,[0.17, 0.59] & $28.9$\,[35.8, 73.7] & $0.1$\,[0.2, 16.7] & confirmed & $P_\mathrm{lit}=207.6$\,d [37]; neighbor \\
42c & WN5o & 5337612324165433472 & $14.50$ & $0.152\pm0.014$ & $0.141^{+0.015}_{-0.014}$ & $7.07^{+0.77}_{-0.68}$ & $3.58\to1.03$ & $1.14$ & $584.1^{+6.9}_{-6.5}$ & $0.39\pm0.15$ & $0.230^{+0.036}_{-0.019}$ & $112.7^{+3.9}_{-4.1}$ & $1.68^{+1.39}_{-0.58}$ & strong &  \\
56-2 & WC9 & 5865749780941355904 & $13.29$ & $0.223\pm0.016$ & $0.211^{+0.011}_{-0.010}$ & $4.75\pm0.24$ & $6.62\to0.60$ & -- & $517.8^{+2.1}_{-2.2}$ & $0.052^{+0.060}_{-0.052}$ & $0.2949^{+0.0109}_{-0.0074}$ & $49.7^{+2.4}_{-2.5}$ & $1.37^{+0.25}_{-0.18}$ & confirmed & NSS Orbital, 515\,d \\
70 & WC9vd+B0I & 5882096598319863936 & $9.23$ & $0.330\pm0.015$ & $0.334\pm0.013$ & $2.99\pm0.12$ & $3.60\to1.79$ & -- & $1010^{+40}_{-33}$ & $0.240^{+0.306}_{-0.057}$ & $0.1140^{+0.0252}_{-0.0044}$ & $77.1^{+6.2}_{-4.3}$ & $0.00519^{+0.00396}_{-0.00062}$ & confirmed & NSS Orbital, 998\,d; $P_\mathrm{dust}=2.8$\,yr? [23] \\
105 & WN9h & 4069167881581956864 & $10.63$ & $0.014\pm0.055$ & $0.304^{+0.076}_{-0.083}$ & $3.29^{+1.24}_{-0.66}$ & $9.22\to1.04$ & $3.49$ & $1207^{+29}_{-31}$ & $0.36^{+0.17}_{-0.13}$ & $0.869^{+0.127}_{-0.050}$ & $133.0^{+5.5}_{-9.2}$ & $2.14^{+3.79}_{-0.70}$ & strong & forced incl. \\
133 & WN5o+O9I & 2059076148587289728 & $6.76$ & $0.538\pm0.011$ & $0.547\pm0.013$ & $1.829^{+0.045}_{-0.042}$ & $2.88\to1.37$ & $1.11$ & $113.99^{+0.27}_{-0.24}$ & $0.63^{+0.19}_{-0.15}$ & $0.133^{+0.051}_{-0.015}$ & $132.3^{+8.2}_{-13.3}$ & $0.148^{+0.265}_{-0.046}$ & confirmed & $P_\mathrm{lit}=113$\,d [30] \\
138 & WN5o+B? & 2060661846184974464 & $7.95$ & $0.585\pm0.020$ & $0.533^{+0.020}_{-0.019}$ & $1.875^{+0.068}_{-0.067}$ & $8.30\to0.95$ & $1.74$ & $1566^{+86}_{-41}$ & $0.139^{+0.188}_{-0.046}$ & $0.577^{+0.061}_{-0.028}$ & $77.8^{+2.2}_{-2.3}$ & $0.069^{+0.022}_{-0.012}$ & confirmed & $P_\mathrm{lit}=1528$\,d [22, 27]; neighbor \\
140 & WC7pd+O4-5 & 2081261372633822592 & $6.66$ & $0.674\pm0.020$ & $0.595^{+0.010}_{-0.011}$ & $1.680^{+0.031}_{-0.028}$ & $9.73\to0.22$ & $2.23$ & $2420^{+350}_{-210}$ & $0.947^{+0.043}_{-0.065}$ & $1.36^{+1.60}_{-0.29}$ & $123.3^{+1.6}_{-16.8}$ & $0.27^{+2.14}_{-0.13}$ & strong & $P_\mathrm{lit}=2895$\,d [31]; $a_0/\sigma<3$ \\
141 & WN5o+O5V-III & 2057563358004716928 & $9.36$ & $0.5305\pm0.0097$ & $0.533^{+0.010}_{-0.012}$ & $1.876^{+0.044}_{-0.036}$ & $2.57\to1.45$ & $1.07$ & $21.682^{+0.024}_{-0.015}$ & $0.364^{+0.529}_{-0.070}$ & $0.0826^{+0.0511}_{-0.0033}$ & $66.0^{+10.0}_{-3.4}$ & $1.06^{+3.52}_{-0.12}$ & confirmed & $P_\mathrm{lit}=21.7$\,d [7] \\
142a & WC8 & 2068434332539101056 & $13.78$ & $0.559\pm0.020$ & $0.560^{+0.016}_{-0.014}$ & $1.785^{+0.046}_{-0.048}$ & $5.40\to1.67$ & $1.63$ & $124.34\pm0.24$ & $0.107^{+0.117}_{-0.040}$ & $0.3406^{+0.0205}_{-0.0092}$ & $130.8^{+5.5}_{-5.1}$ & $1.94^{+0.41}_{-0.21}$ & strong &  \\
143 & WC4+OB? & 2064136925704910080 & $10.86$ & $0.494\pm0.025$ & $0.524^{+0.020}_{-0.026}$ & $1.909^{+0.099}_{-0.069}$ & $8.67\to0.46$ & $2.72$ & $887.7^{+5.8}_{-5.5}$ & $0.278^{+0.045}_{-0.040}$ & $0.699^{+0.026}_{-0.022}$ & $134.2^{+4.1}_{-3.7}$ & $0.402^{+0.073}_{-0.049}$ & confirmed & NSS Orbital, 888\,d \\
\hline
\end{tabular}
\tablefoot{$\varpi_\mathrm{c,DR4}$ (DR4) and $\varpi_\mathrm{c}$ (our 12-par fit): parallax minus \texttt{tentative\_parallax\_bias}, errors with a 0.007 mas floor; $d=1/\varpi_\mathrm{c}$. Every orbit is significant at $p<10^{-3}$. Errors are 16--84\,\% bootstrap ranges. $f(M)=(a_0/\varpi_\mathrm{c})^3/P^2$ is the photocenter mass function. Labels: confirmed: the period matches an independent literature or DR4 NSS period; strong: a significant orbit without such a match or with a weaker constraint. Notes: NSS: DR4 non-single-star orbit (for WR\,70 and 56-2 also their DR4 \texttt{gaia\_source} astrometry, hence no RUWE); neighbor: a second source in the Gaia windows (multi-peak transits); $P>1.5T$: period well beyond the observing span $T$; $a_0/\sigma<3$: weakly constrained orbit size; forced incl.: initially below our parallax cut, recovered by the orbit fit. $P>\ldots$: the fit runs to the edge of the period search (11\,000\,d), so only a lower limit is given (the 16th percentile of the bootstrap) and no $f(M)$. References for the literature periods: [7]~\citet{1998Marchenko}; [16]~\citet{2009Williams}; [22]~\citet{2013Palate}; [23]~\citet{2013Williams}; [27]~\citet{2024Holdsworth}; [30]~\citet{2021Richardson}; [31]~\citet{2021Thomas}; [37]~\citet{2026Gosset}.}
\end{sidewaystable*}

\begin{sidewaystable*}
\caption{\label{tab:12par_flagged}Stars with a significant 12-parameter signal whose orbit is not established (period on a scan-law alias or eccentricity at the 0.99 bound). 
}
\centering
\scriptsize
\setlength{\tabcolsep}{1.9pt}
\renewcommand{\arraystretch}{1.3}
\begin{tabular}{lllcccccccccccl>{\raggedright\arraybackslash}p{3.2cm}}
\hline\hline
WR & SpType & Gaia DR4 ID & $G$ & $\varpi_\mathrm{c,DR4}$ & $\varpi_\mathrm{c}$ & $d$ & $\chi^2_\mathrm{red}$ 5$\to$12 & RUWE & $P$ & $e$ & $a_0$ & $i$ & $f(M)$ & Label & Notes \\
 &  &  & (mag) & (mas) & (mas) & (kpc) &  &  & (d) &  & (mas) & (deg) & (M$_\odot$) &  &  \\
\hline
14 & WC7+? & 5328783280128054784 & $8.63$ & $0.548\pm0.012$ & $0.542^{+0.015}_{-0.017}$ & $1.844^{+0.059}_{-0.049}$ & $4.17\to1.86$ & $1.27$ & $91.32^{+0.16}_{-0.25}$ & $0.744^{+0.246}_{-0.050}$ & $0.29^{+1.05}_{-0.01}$ & $76.3^{+10.6}_{-3.2}$ & $2.5^{+2.2}_{-1.4}$ & candidate & scan signal; neighbour \\
68a & WN6o+O5.5-6 & 5882956313277086336 & $12.65$ & $0.309\pm0.012$ & $0.318\pm0.014$ & $3.15^{+0.15}_{-0.14}$ & $4.97\to2.23$ & $1.25$ & $17.0197^{+0.0044}_{-0.0060}$ & $0.99^{+0.00}_{-0.17}$ & $0.274^{+0.053}_{-0.083}$ & $77.6^{+14.0}_{-8.0}$ & -- & candidate & $P_\mathrm{lit}=5.22$\,d [25]; scan signal; neighbour; $e$ at bound; $a_0/\sigma<3$ \\
98a & WC8-9vd+? & 4056719657597352832 & $15.27$ & $0.458\pm0.050$ & $0.423^{+0.074}_{-0.080}$ & $2.37^{+0.55}_{-0.35}$ & $5.18\to1.46$ & $1.40$ & $527.9^{+7.8}_{-6.9}$ & $0.99^{+0.00}_{-0.35}$ & $7.50^{+0.44}_{-6.21}$ & $86.4^{+0.5}_{-10.5}$ & -- & candidate & $P_\mathrm{dust}=1.54$\,yr [8, 14]; $e$ at bound; $a_0/\sigma<3$ \\
148-1 & WN6+O6.5V & 2070186369963278080 & $10.36$ & $0.339\pm0.013$ & $0.324\pm0.013$ & $3.08^{+0.13}_{-0.12}$ & $8.26\to1.76$ & $1.63$ & $2.215804^{+0.000084}_{-0.000080}$ & $0.984^{+0.006}_{-0.104}$ & $0.491^{+0.116}_{-0.034}$ & $105\pm11$ & -- & candidate & EB, $P_\mathrm{lit}=4.43$\,d [33]; $P\approx P_\mathrm{lit}/2$; $P<10$\,d; $e$ at bound; $a_0/\sigma<3$ \\
\hline
\end{tabular}
\tablefoot{Columns as in Table~\ref{tab:12par}. These signals are significant, but the orbit is not established, so the elements are given for completeness only. All of them are therefore candidates, displaying a scan signal, an implausible $f(M)$ or $P<10$\,d without a literature period. Notes: scan signal: the signal may come from a resolved neighbor, through the scanning geometry; neighbor: a second source in the {\it Gaia} windows; $e$ at bound: at the fit limit $e=0.99$; $a_0/\sigma<3$: weakly constrained orbit size; EB: eclipsing binary. References for the literature periods: [8]~\citet{1999Monnier}; [14]~\citet{2003Williams}; [25]~\citet{2015Collado}; [33]~\citet{2024Marin}.}
\end{sidewaystable*}

\begin{sidewaystable*}
\caption{\label{tab:9par}Stars whose adopted model is acceleration + jerk (9-parameter).}
\centering
\scriptsize
\setlength{\tabcolsep}{3pt}
\renewcommand{\arraystretch}{1.3}
\begin{tabular}{lllcccccccccccc>{\raggedright\arraybackslash}p{3.2cm}}
\hline\hline
WR & SpType & Gaia DR4 ID & $G$ & $\varpi_\mathrm{c,DR4}$ & $\varpi_\mathrm{c}$ & $d$ & $\Delta\varpi/\sigma$ & $\chi^2_\mathrm{red}$ 5$\to$9 & RUWE & $g_{\alpha*}$ & $g_\delta$ & $\dot g_{\alpha*}$ & $\dot g_\delta$ & $S_\mathrm{acc}$ & Notes \\
 &  &  & (mag) & (mas) & (mas) & (kpc) &  &  &  & (mas\,yr$^{-2}$) & (mas\,yr$^{-2}$) & (mas\,yr$^{-3}$) & (mas\,yr$^{-3}$) &  &  \\
\hline
21 & WN5o+O4-6 & 5255569549619300096 & $9.51$ & $0.2773\pm0.0096$ & $0.2829^{+0.0078}_{-0.0117}$ & $3.534^{+0.152}_{-0.094}$ & $0.4$ & $2.35\to1.16$ & $1.06$ & $-0.0395^{+0.0068}_{-0.0054}$ & $0.0114^{+0.0078}_{-0.0048}$ & $-0.076^{+0.014}_{-0.010}$ & $-0.043^{+0.014}_{-0.010}$ & $6.6$ & $P_\mathrm{lit}=8.25$\,d [9] \\
37 & WN4b & 5337185679290680320 & $14.15$ & $0.130\pm0.012$ & $0.138^{+0.013}_{-0.014}$ & $7.25^{+0.79}_{-0.64}$ & $0.4$ & $1.72\to1.31$ & $0.99$ & $-0.0467^{+0.0080}_{-0.0091}$ & $-0.0075^{+0.0071}_{-0.0082}$ & $-0.021^{+0.016}_{-0.014}$ & $0.007^{+0.017}_{-0.018}$ & $5.4$ &  \\
50 & WC7+OB & 5868490073157482496 & $11.54$ & $0.235\pm0.013$ & $0.229\pm0.012$ & $4.37^{+0.25}_{-0.22}$ & $-0.4$ & $5.58\to1.03$ & $1.20$ & $0.0810^{+0.0047}_{-0.0070}$ & $-0.1038^{+0.0094}_{-0.0057}$ & $0.019^{+0.011}_{-0.017}$ & $0.002^{+0.013}_{-0.021}$ & $18.1$ &  \\
65 & WC9d+OB? & 5876932844981435904 & $12.19$ & $0.349\pm0.011$ & $0.360^{+0.019}_{-0.014}$ & $2.78^{+0.12}_{-0.14}$ & $0.6$ & $4.54\to2.93$ & $1.18$ & $-0.0717^{+0.0076}_{-0.0086}$ & $0.0183^{+0.0072}_{-0.0075}$ & $0.078^{+0.018}_{-0.022}$ & $-0.053^{+0.023}_{-0.016}$ & $8.2$ & $P_\mathrm{dust}\approx4.8$\,yr [26] \\
67 & WN6o & 5876955556746594048 & $11.27$ & $0.338\pm0.013$ & $0.364^{+0.019}_{-0.018}$ & $2.75\pm0.14$ & $1.1$ & $2.68\to2.31$ & $1.17$ & $-0.0286^{+0.0057}_{-0.0122}$ & $0.0039^{+0.0115}_{-0.0079}$ & $0.109^{+0.030}_{-0.020}$ & $-0.051^{+0.011}_{-0.024}$ & $2.9$ &  \\
69 & WC9d+OB & 5875086524484367232 & $9.03$ & $0.329\pm0.024$ & $0.3415^{+0.0085}_{-0.0152}$ & $2.929^{+0.136}_{-0.071}$ & $0.5$ & $8.49\to0.23$ & $2.00$ & $0.3848^{+0.0028}_{-0.0084}$ & $0.2548^{+0.0040}_{-0.0080}$ & $0.207^{+0.013}_{-0.016}$ & $-0.199^{+0.013}_{-0.016}$ & $29.1$ &  \\
93 & WC7+O7-9 & 5976045567560658560 & $9.86$ & $0.558\pm0.022$ & $0.608^{+0.016}_{-0.017}$ & $1.646^{+0.048}_{-0.043}$ & $1.8$ & $10.33\to0.86$ & $1.69$ & $0.204^{+0.018}_{-0.016}$ & $-0.130^{+0.011}_{-0.015}$ & $0.173^{+0.040}_{-0.033}$ & $0.407^{+0.032}_{-0.026}$ & $12.5$ & NSS JerkColour \\
125 & WC7ed+O9III & 4515628288919542784 & $11.96$ & $0.125\pm0.010$ & $0.144^{+0.010}_{-0.011}$ & $6.93^{+0.58}_{-0.46}$ & $1.3$ & $3.67\to1.48$ & $1.11$ & $0.0345^{+0.0050}_{-0.0054}$ & $0.0770^{+0.0059}_{-0.0060}$ & $0.024^{+0.014}_{-0.013}$ & $0.030\pm0.012$ & $13.8$ & $P_\mathrm{lit}=10272$\,d [34] \\
125-1 & WC8 & 1825418588978011648 & $13.33$ & $0.177\pm0.011$ & $0.171^{+0.015}_{-0.014}$ & $5.86^{+0.54}_{-0.46}$ & $-0.4$ & $2.58\to1.94$ & $1.09$ & $0.0160^{+0.0056}_{-0.0109}$ & $-0.0499^{+0.0070}_{-0.0064}$ & $-0.008^{+0.017}_{-0.015}$ & $-0.019^{+0.025}_{-0.012}$ & $6.3$ &  \\
137 & WC7pd+O9 & 2060508777869902592 & $7.77$ & $0.567\pm0.014$ & $0.533^{+0.014}_{-0.015}$ & $1.878^{+0.056}_{-0.048}$ & $-1.7$ & $4.93\to0.94$ & $1.25$ & $-0.1727^{+0.0088}_{-0.0069}$ & $0.0780^{+0.0130}_{-0.0075}$ & $0.025^{+0.016}_{-0.014}$ & $-0.012^{+0.023}_{-0.020}$ & $19.4$ & $P_\mathrm{lit}=4783$\,d [36] \\
147 & WN8(h)+B0.5V & 2064671253991921408 & $10.94$ & $0.701\pm0.024$ & $0.678^{+0.043}_{-0.041}$ & $1.475^{+0.095}_{-0.088}$ & $-0.5$ & $6.45\to4.18$ & $1.56$ & $-0.098^{+0.039}_{-0.030}$ & $0.122^{+0.028}_{-0.031}$ & $-0.447^{+0.071}_{-0.060}$ & $-0.248^{+0.077}_{-0.072}$ & $4.3$ & neighbour; crowded \\
148 & WN8h+ & 2182307453299864064 & $10.15$ & $0.1396\pm0.0095$ & $0.1317^{+0.0089}_{-0.0100}$ & $7.60^{+0.62}_{-0.48}$ & $-0.6$ & $1.85\to1.30$ & $1.00$ & $-0.0355^{+0.0057}_{-0.0086}$ & $0.0180^{+0.0074}_{-0.0067}$ & $-0.025^{+0.016}_{-0.014}$ & $0.005^{+0.017}_{-0.014}$ & $6.0$ &  \\
153 & WN6o/CE+O6I & 2006219978921880192 & $8.84$ & $0.263\pm0.010$ & $0.2570^{+0.0126}_{-0.0098}$ & $3.89^{+0.15}_{-0.18}$ & $-0.4$ & $3.11\to2.07$ & $1.11$ & $-0.0520^{+0.0074}_{-0.0071}$ & $-0.0245^{+0.0096}_{-0.0074}$ & $-0.014^{+0.019}_{-0.018}$ & $-0.039^{+0.020}_{-0.017}$ & $6.4$ & $P_\mathrm{lit}=6.69$ and $3.47$\,d [11] \\
158 & WN7h & 2012912500041834752 & $10.74$ & $0.248\pm0.011$ & $0.244^{+0.018}_{-0.015}$ & $4.10^{+0.27}_{-0.28}$ & $-0.2$ & $4.32\to3.34$ & $1.32$ & $-0.0581^{+0.0129}_{-0.0099}$ & $-0.030^{+0.015}_{-0.011}$ & $0.002^{+0.035}_{-0.015}$ & $-0.020^{+0.023}_{-0.026}$ & $5.2$ &  \\
\hline
\end{tabular}
\tablefoot{$\varpi_\mathrm{c,DR4}$ (DR4) and $\varpi_\mathrm{c}$ (our fit): parallax minus \texttt{tentative\_parallax\_bias}, errors with a 0.007 mas floor; $d=1/\varpi_\mathrm{c}$; $\Delta\varpi/\sigma$, their difference over the combined error. $\chi^2_\mathrm{red}$: before and after adding the acceleration terms. Every solution is significant at $p<10^{-3}$ against the 5-parameter model. Accelerations and jerks at epoch 2017.5 (DR4 NSS convention), with 16--84\,\% bootstrap errors; $S_\mathrm{acc}$, their significance. All are candidates: an acceleration gives no period. Notes: NSS: DR4 non-single-star entry; neighbor: a second source in the {\it Gaia} windows (multi-peak transits); crowded: nearly every transit is multi-peak, most likely an artifact of a resolved pair. References for the literature periods: [9]~\citet{1999aNiemela}; [11]~\citet{2002Demers}; [26]~\citet{2015Williams}; [34]~\citet{2024Richardson}; [36]~\citet{2024bRichardson}.}
\end{sidewaystable*}

\begin{table*}
\caption{\label{tab:nss}Our solutions compared with the DR4 NSS catalog for the four overlapping stars.}
\centering
\scriptsize
\setlength{\tabcolsep}{2.4pt}
\renewcommand{\arraystretch}{1.3}
\begin{tabular}{llcccccccccccc}
\hline\hline
WR & DR4 NSS & $\varpi_\mathrm{c}$ & $\varpi_\mathrm{c,NSS}$ & $\Delta/\sigma$ & $P$ / $g_{\alpha*}$ & NSS & $\Delta/\sigma$ & $e$ / $g_\delta$ & NSS & $\Delta/\sigma$ & $a_0$ & NSS & $\Delta/\sigma$ \\
 & type & (mas) & (mas) &  & (d) / (mas\,yr$^{-2}$) &  &  & / (mas\,yr$^{-2}$) &  &  & (mas) & (mas) &  \\
\hline
WR\,56-2 & Orbital & $0.211\pm0.011$ & $0.223\pm0.016$ & $-0.7$ & $517.8\pm2.1$ & $515.4\pm3.3$ & $0.6$ & $0.052\pm0.056$ & $0.058\pm0.072$ & $-0.1$ & $0.2949\pm0.0092$ & $0.294\pm0.014$ & $0.0$ \\
WR\,70 & Orbital & $0.334\pm0.013$ & $0.330\pm0.015$ & $0.2$ & $1010\pm37$ & $998\pm37$ & $0.2$ & $0.24\pm0.18$ & $0.21\pm0.23$ & $0.1$ & $0.114\pm0.015$ & $0.103\pm0.012$ & $0.6$ \\
WR\,93 & JerkColour & $0.608\pm0.017$ & $0.606\pm0.013$ & $0.1$ & $0.204\pm0.017$ & $0.201\pm0.011$ & $0.2$ & $-0.130\pm0.013$ & $-0.1312\pm0.0089$ & $0.1$ &  &  &  \\
WR\,143 & Orbital & $0.524\pm0.023$ & $0.544\pm0.019$ & $-0.7$ & $887.7\pm5.6$ & $888.5\pm6.2$ & $-0.1$ & $0.278\pm0.042$ & $0.215\pm0.051$ & $0.9$ & $0.699\pm0.024$ & $0.703\pm0.024$ & $-0.1$ \\
\hline
\end{tabular}
\tablefoot{Parallaxes are corrected with \texttt{tentative\_parallax\_bias}, errors include the 0.007 mas floor. Our errors for the orbits are the wild-bootstrap values of Table~\ref{tab:12par}; for WR\,93 our 9-par fit is compared with the DR4 JerkColour solution (columns 6--11 then hold $g_{\alpha*}$ and $g_\delta$). $\Delta/\sigma$ uses our and the DR4 errors in quadrature; both solutions come from the same epoch data, so the errors are not independent and $\Delta/\sigma$ is a lower limit on the significance of a difference. Not shown: $i$, $\Omega$, $\omega$ and $T_\mathrm{p}$ (Table~\ref{tab:12par_angles}) agree with DR4 within $|\Delta/\sigma|\le1.0$, and the jerk of WR\,93 within $0.3$. The remaining differences reflect processing: DR4 fits its own astrometric jitter, may reject one transit, and has no chromaticity term in its orbital model (ours fits the pseudocolor).}
\end{table*}

\begin{table}
\caption{\label{tab:12par_angles}Orientation of the orbits in Table~\ref{tab:12par}.}
\centering
\small
\renewcommand{\arraystretch}{1.3}
\begin{tabular}{lccc}
\hline\hline
WR & $\omega$ & $\Omega$ & $T_\mathrm{p}$ \\
 & (deg) & (deg) & (BJD$-$2\,450\,000) \\
\hline
19 & $26^{+152}_{-5}$ & $173.9^{+10.7}_{-4.3}$ & $7940^{+62}_{-92}$ \\
25 & $25\pm90$ & $122^{+34}_{-54}$ & $7838^{+35}_{-32}$ \\
42c & $95\pm22$ & $105.4^{+5.2}_{-6.3}$ & $7881^{+34}_{-36}$ \\
56-2 & $158^{+85}_{-30}$ & $171.2^{+2.6}_{-2.8}$ & $7817^{+120}_{-40}$ \\
70 & $263^{+58}_{-47}$ & $116.1^{+6.2}_{-5.3}$ & $8160^{+160}_{-120}$ \\
105 & $265^{+124}_{-18}$ & $16^{+14}_{-19}$ & $7599^{+104}_{-54}$ \\
133 & $253^{+15}_{-128}$ & $165^{+18}_{-12}$ & $7921.8^{+3.5}_{-5.1}$ \\
138 & $75^{+45}_{-66}$ & $124.2^{+1.8}_{-2.0}$ & $8260^{+190}_{-280}$ \\
140 & $235$\,[251, 402] & $3^{+17}_{-16}$ & $7737.1^{+8.8}_{-5.3}$ \\
141 & $127^{+124}_{-53}$ & $126.4^{+7.7}_{-10.3}$ & $7931.5^{+6.2}_{-4.2}$ \\
142a & $341^{+134}_{-56}$ & $4.8^{+4.2}_{-7.1}$ & $7942^{+11}_{-14}$ \\
143 & $135\pm12$ & $151.5^{+4.5}_{-4.0}$ & $7521^{+25}_{-28}$ \\
\hline
\end{tabular}
\tablefoot{$\omega$: argument of periastron of the photocenter; $\Omega$: position angle of the ascending node (the usual $180^\circ$ ambiguity of astrometry-only orbits applies to $\omega$ and $\Omega$ together); $T_\mathrm{p}$: time of periastron. Errors as in Table~\ref{tab:12par}; a bracket gives the 16--84\,\% range where the best fit lies outside it.}
\end{table}

\begin{table*}
\caption{\label{tab:5par}Stars whose adopted model is single-star (5-par) astrometry: the first 5 of 246.}
\centering
\footnotesize
\setlength{\tabcolsep}{3pt}
\renewcommand{\arraystretch}{1.2}
\begin{tabular}{lllccccc>{\raggedright\arraybackslash}p{3.9cm}}
\hline\hline
WR & SpType & Gaia DR4 ID & $G$ & $\varpi_\mathrm{c}$ & $d$ & $\chi^2_\mathrm{red}$ & RUWE & Notes \\
 &  &  & (mag) & (mas) & (kpc) &  &  &  \\
\hline
1 & WN4b & 524101256981955200 & $9.81$ & $0.3481\pm0.0100$ & $2.873^{+0.085}_{-0.080}$ & $1.70$ & $1.02$ &  \\
3 & WN3ha & 508955656105078912 & $10.59$ & $0.408\pm0.010$ & $2.452^{+0.064}_{-0.061}$ & $1.76$ & $0.99$ &  \\
3-1 & WN4 & 512856654641310976 & $13.90$ & $0.171\pm0.012$ & $5.86^{+0.43}_{-0.38}$ & $1.04$ & $1.04$ &  \\
4 & WC5+? & 454818035714964992 & $9.70$ & $0.400\pm0.012$ & $2.502^{+0.076}_{-0.072}$ & $1.53$ & $1.05$ &  \\
5 & WC6 & 460606178458202496 & $10.08$ & $0.383\pm0.011$ & $2.608^{+0.077}_{-0.073}$ & $1.41$ & $1.03$ &  \\
\hline
\end{tabular}
\tablefoot{The full table (246 stars) is available at the CDS. $\varpi_\mathrm{c}$: parallax minus \texttt{tentative\_parallax\_bias}, error with a 0.007 mas systematic floor in quadrature. Our 5-par fit (binned along-scan data, DR4 excess noise) reproduces the DR4 parallax and its formal error for every star, so a single column is given. $d=1/\varpi_\mathrm{c}$. $\chi^2_\mathrm{red}$: our 5-par fit; RUWE from DR4 \texttt{gaia\_source}. SpType is the first catalog entry. Notes: known spectroscopic binaries (SB2) and their literature period $P_\mathrm{lit}$; crowded: almost every transit is flagged multi-peak (a resolved or near-resolved neighbor), so the photocenter is ill-defined and the 5-par model means no detectable signal, not a single star.}
\end{table*}

\end{appendix}

\end{document}